\documentclass[10pt,twocolumn,letterpaper]{article}
\usepackage[utf8]{inputenc}
\usepackage[T1]{fontenc}
\usepackage{lmodern}
\usepackage[final]{microtype}
\usepackage{amsmath,amssymb,bm,textcomp}
\usepackage[letterpaper,top=0.85in,bottom=0.85in,left=0.72in,right=0.72in,columnsep=0.27in,headsep=0.22in]{geometry}
\usepackage{graphicx,array,calc,booktabs}
\usepackage[dvipsnames]{xcolor}
\usepackage[font=small,labelsep=period,justification=justified,singlelinecheck=true,skip=6pt]{caption}
\usepackage[super,sort&compress,comma]{natbib}
\usepackage{titlesec}
\usepackage{fancyhdr}
\usepackage[colorlinks=true,linkcolor=MidnightBlue,citecolor=MidnightBlue,urlcolor=MidnightBlue]{hyperref}

\renewcommand{\thesection}{\Roman{section}}
\titleformat{\section}{\centering\normalfont\small\bfseries}{\thesection.}{0.5em}{\MakeUppercase}
\titlespacing*{\section}{0pt}{14pt plus 3pt minus 2pt}{7pt plus 2pt}
\fancypagestyle{first}{\fancyhf{}\fancyfoot[C]{\footnotesize\thepage}}
\makeatletter
\renewcommand\@biblabel[1]{\textsuperscript{#1}}
\makeatother

\let\oldthebibliography\thebibliography
\renewcommand{\thebibliography}[1]{\oldthebibliography{#1}\footnotesize\setlength{\itemsep}{1.5pt plus 0.5pt}\setlength{\parskip}{0pt}}

\begin{document}
\twocolumn[{%
\thispagestyle{first}
\begin{center}
{\Large\bfseries\begin{minipage}{0.9\textwidth}\centering\linespread{1.15}\selectfont Extensibility-Enriched Constant Shear Viscosity Polymer Solutions with Distinct Pinching Dynamics and Extensional Rheology\end{minipage}\par}
\vspace{12pt}
{\normalsize Cheryl Lynn Slykas,\textsuperscript{1,2} Louis Bro\~{n}oso Eda\~{n}o,\textsuperscript{1} Miriam Jabr,\textsuperscript{1} Bader Hasan,\textsuperscript{1}\\ Damien Christian Vadillo,\textsuperscript{2} and Vivek Sharma\textsuperscript{1,\,a)}\par}
\vspace{8pt}
{\small\itshape \textsuperscript{1)}Department of Chemical Engineering, University of Illinois at Chicago, Chicago, IL 60607, USA\\
\textsuperscript{2)}Corporate Research Analytical Laboratory, 3M, Maplewood, MN 55144, USA\par}
\vspace{4pt}
{\footnotesize \textsuperscript{a)}Author to whom correspondence should be addressed: \href{mailto:viveks@uic.edu}{viveks@uic.edu}\par}
\vspace{4pt}
{\footnotesize (Dated: \today)\par}
\vspace{12pt}
\begin{minipage}{0.84\textwidth}
\small\setlength{\parindent}{0pt}
The extensional rheology of unentangled polymer solutions depends strongly on the extensibility (\emph{L}\textsubscript{E}): a dimensionless measure of the size of a fully stretched chain scaled by the equilibrium unperturbed coil size. In this contribution, we elucidate how ultrahigh-extensibility (\emph{L\textsubscript{Eu}}) polymers influence the pinching dynamics and extensional rheology of \emph{extensibility-enriched constant viscosity} (\emph{ee-cv}) polymer solutions formulated by blending two dilute solutions with comparable shear viscosity and degree of overlap (Berry number, Be): one containing an \emph{L\textsubscript{Eu}} polymer and the other a polymer of much lower \emph{L\textsubscript{E}}. Using dripping-onto-substrate (DoS) rheometry protocols, we contrast the response to extensional flows that spontaneously arise within fluid necks undergoing capillarity-driven pinching. We illustrate that adding a relatively small fraction (\textless{} 10\%) of the \emph{L}\textsubscript{Eu} solution is sufficient to dominate the measured extensional rheology, substantially changing the filament lifespan (\(t_{f}\)), extensional relaxation time (\(\lambda_{E}\)), and transient extensional viscosity (\(\eta_{E}\)). Characterizing \emph{ee-cv} solutions helps to elucidate how extensibility influences the inertiocapillary-elastocapillary transition, the elastocapillary response, and the extensional rheology of polymer solutions. Aqueous \emph{ee-cv} polymer solutions differ from conventional Boger fluids, which are dilute polymer solutions in a high-viscosity solvent with constant shear viscosity and elasticity measurable by torsional rheometry. The \emph{ee-cv} polymer solutions exhibit no measurable elasticity on a torsional rheometer, yet exhibit elastocapillary pinching, with \(t_{f}\), \(\lambda_{E}\) and \(\eta_{E}\) that are strongly enhanced and tunable by increasing the \emph{L}\textsubscript{Eu} fraction. Extensibility enrichment offers a pragmatic pathway to the macromolecular engineering of polymeric solutions and formulations, providing better control over stringiness, sprayability, spinnability, and processability.

\vspace{6pt}
{\footnotesize\textit{Keywords:} Extensional relaxation time, spinnability, rheology, stringiness, capillary breakup, dripping-onto-substrate rheometry, extensibility.\par}
\end{minipage}
\end{center}
\vspace{16pt}
}]

\section{Introduction}

The macromolecular response to streamwise gradients in extensional flow fields within pinching necks influences the performance and processing viability of polymeric liquids in applications such as jetting and spraying,\cite{r1,r2,r3,r4,r5} dispensing,\cite{r6,r7,r8,r9} fiber spinning,\cite{r10,r11} printing and coating,\cite{r11,r12} and capillarity-driven rheometry.\cite{r1,r2,r3,r4,r5,r6,r7,r8,r13,r14,r15,r16,r17,r18,r19,r20} Often, the added polymer with concentration, \emph{c} -- a few ppm to \textless1 wt.\% -- is dilute, with \(c/c^{*} \leq 1\), where the overlap concentration, \emph{c}\textsuperscript{*} is the value of \emph{c} at which the volume per coil equals the coil volume.\cite{r21} The shear viscosity of dilute solutions rises linearly with \emph{c} or the number density of coils,\cite{r21,r22,r23} at most to twice the solvent viscosity, \(\eta_{s}\). In torsional rheometry, elasticity typically manifests as (a) the first normal stress difference \(N_{1}\) in steady shear, (b) the elastic modulus \(G^{'}\) in oscillatory shear, or (c) the longest relaxation time, \(\lambda\) determined from the stress relaxation modulus \(G(t)\), the onset of shear thinning in \(\eta(\dot{\gamma})\) \emph{vs} \(\dot{\gamma}\) plots, the ratio \(N_{1}/{2\eta\dot{\gamma}}^{2}\) or cross-over between \(G^{'} - G''\) (elastic and viscous moduli) in SAOS.\cite{r21,r22,r23} Standard torsional rheometers cannot measure the elasticity of low-viscosity polymer solutions in solvents such as water, but viscoelastic effects of polymer addition alter drop-size distribution in jetting and spraying; spinning, printing, and coating behavior; and sensory properties such as stringiness.\cite{r1,r2,r3,r4,r5,r6,r7,r8,r9,r10,r11,r12,r13,r14,r15,r16,r17,r18,r19,r20} This contrast arises from differences in extensional rheology and stretched polymer dynamics, which are sensitive to extensibility, \(L_{E} = R_{\text{max}}/\left\langle R_{\mathit{0}}^{2} \right\rangle^{1/2}\ \), the ratio of the fully stretched chain size, \(R_{\text{max}}\) to the root mean square radius, \(\left\langle R_{\mathit{0}}^{2} \right\rangle^{1/2}\). The Kuhn segment length and number, \emph{b\textsubscript{K}} and \emph{N\textsubscript{K}} (= R\textsubscript{max}/\emph{b\textsubscript{K}}), together with solvent quality (exponent \(\nu\)), set \(L_{E} = N_{K}^{1 - \nu}\). A variety of free-surface flows and instabilities\cite{r1,r2,r3,r4,r5,r6,r7,r8,r9,r10,r11,r12,r13,r14,r15,r16,r17,r18,r19,r20} are sensitive to ppm-level amounts of ultrahigh extensibility, \emph{L\textsubscript{Eu}} fraction, which have no discernible influence on shear viscosity, \(\eta_{\mathit{0}}\). Since many commercial, cost-effective polymers are polydisperse, and their M\textsubscript{w} distribution is often unknown, a persistent question is how to characterize and predict the influence of \emph{L\textsubscript{Eu}} fraction on rheology and processability, which motivates this study.

Shear flows mildly perturb polymer coils, which relax to their equilibrium conformation over the relaxation time, \(\lambda\). In a single-coil limit, \(\lambda =\) \(\lambda_{Z}\) or the Zimm relaxation time, which accounts for intrachain excluded volume (EV) and hydrodynamic interactions.\cite{r13,r14,r15,r16,r17,r21,r22,r23} Flexible high-\emph{M}\textsubscript{w} polymers, however, stretch and orient significantly in strong extensional flows. Even dilute amounts of polymer delay the pinching of necks formed by dripping,\cite{r6,r7,r20,r24} jetting,\cite{r1,r4,r25,r26} or stretching liquid bridges\cite{r3,r12,r18,r19,r27,r28,r29} compared with Newtonian fluids.\cite{r12,r30,r31,r32,r33,r34} For Newtonian fluids, the minimum radius of the pinching neck decreases as \(R \propto \left( t_{f} - t \right)^{n_{e}}\) and the time to pinch-off, \(\left( t_{f} - t \right)\) is measured relative to the filament lifespan, \emph{t\textsubscript{f}}. The interplay of capillary, inertial, and viscous stresses, as set by surface tension, \(\Gamma\), viscosity, \(\eta\) , and density, \(\rho\), dictates the pinching dynamics. The three fluid properties and a characteristic size (the nozzle size, \emph{R}\textsubscript{\textit{0}}), combine as the Ohnesorge number, \(Oh = \eta/\left( \rho\Gamma R_{\mathit{0}} \right)^{1/2}\), a dimensionless measure of viscous effects.\cite{r12,r32,r33,r34} The power-law exponent is \emph{n\textsubscript{e}} = 2/3 for inertiocapillary (IC) pinching, where inertial forces dominate (\emph{Oh} \textless{} 1), and \emph{n\textsubscript{e}} = 1 for viscocapillary (VC) pinching, where viscous forces dominate \((Oh > 1\).)\cite{r12,r30,r31,r32,r33,r34} Often, viscoelastic stresses produce an additional elastocapillary (EC) regime (onset at \emph{t\textsubscript{c}}),\cite{r1,r2,r3,r15,r35} that drives a slower, exponential decrease in radius, \(R \propto \exp\lbrack - \left( t - t_{c} \right)/3\lambda_{E}\rbrack\). Analysis of neck pinching yields a measurement of the extensional relaxation time, \(\lambda_{E}\), forming the basis of capillarity-based techniques such as dripping, jetting, Trimaster, and dripping-onto-substrate (DoS)\cite{r1,r2,r3,r5,r6,r7,r8,r9,r10,r11,r12,r13,r14,r15,r16,r17,r27}. Often, for \(c/c^{*} \leq 1\), experimental \(\lambda_{E} > \lambda\) (shear relaxation time) with the enhancement determined by macromolecular properties.\cite{r3,r7,r12,r13,r14,r15,r16,r17} A transient extensional viscosity, \({\eta_{E} \equiv \eta}_{E}\left( \dot{\varepsilon},\ t \right)\ \)can be obtained from the ratio of capillary stress, \(\Gamma/R\) and extensional rate, \(\dot{\varepsilon} = - 2\dot{R}/R\). For solutions of highly flexible and extensible polymers, \(\eta_{E}\) exceeds the shear viscosity, \(\eta\) by several orders of magnitude, largely owing to the \emph{L\textsubscript{Eu}} chains.\cite{r11,r12,r13,r14,r15,r16,r17,r29,r35,r36}

We previously coined \emph{\textquotesingle extensibility-enriched spinnability\textquotesingle{}} to describe the improved spinnability\cite{r37} observed when a small amount of \emph{L\textsubscript{Eu}} polymer is added to the spinning dope. Fiber-spinning dopes are typically nondilute, often entangled, and strongly shear-thinning. At relatively low concentration, an \emph{L\textsubscript{Eu}} additive (of the same or different chemistry) has minimal effect on shear viscosity but changes spinnability. Yu \emph{et al.}\cite{r38} showed that adding a minority \emph{L\textsubscript{Eu}} fraction to unentangled PEO solutions with \emph{L\textsubscript{El}} (much lower \emph{L\textsubscript{E}}) increased electrospinnability, which correlated with the higher \(\lambda_{E}\) and \(\eta_{E}\) observed in CaBER studies.\cite{r38} Palangetic \emph{et al.}\cite{r36} correlated the minimum electrospinnability concentration, \emph{c\textsubscript{spin,}} in experiments for poly(methyl methacrylate) solutions with an extensibility-averaged molecular weight \(M_{L} = \left( \sum_{i}^{}w_{i}M_{i}^{1 + v} \right)^{1/(v + 1)}\), obtaining \(c_{spin}\ \sim\ M_{L}^{- (v + 1)}\ \sim\ M_{L}^{- 1.566}\). Merchiers \emph{et al}.\cite{r37} showed that adding the \emph{L\textsubscript{Eu}} fraction also facilitates centrifugal force spinning of nominally unentangled polystyrene (PS) solutions. Calabrese et al.\cite{r39} used a similar PS blend to characterize the impact of the \emph{L\textsubscript{Eu}} fraction on \(\lambda_{E} \propto c^{m}\) using CaBER for viscous PS solutions (\emph{Oh} \textgreater{} 1), but by focusing on Zimm dynamics, neglected the influence of \emph{L\textsubscript{E}} on chain stretching, conformation-dependent drag, and the value of \emph{m}. In their blends, the \(\lambda_{E}\) reflected changes in both molecular weight and concentration.

Here, we systematically investigate the influence of \emph{L\textsubscript{Eu}} fraction on pinching dynamics and shear and extensional rheology of blends formed using two dilute poly(ethylene oxide) (PEO) solutions: one containing an \emph{L\textsubscript{Eu}} PEO (\emph{M\textsubscript{w}} = 5000 kDa) and the other \emph{L\textsubscript{El}} PEO (600 kDa). Because \(c^{*}\sim 1/\lbrack\eta\rbrack\) is set by intrinsic viscosity \(\lbrack\eta\rbrack = KM^{a}\) with \(a = 3\nu - 1\), as \emph{M\textsubscript{w}} increases, \(c^{*}\) decreases, and a comparable degree of overlap, \(c/c^{*}\) or Berry number, \(Be = c\lbrack\eta\rbrack = c/c^{*}\) requires a lower concentration.\cite{r13,r14,r15,r16,r17,r21,r22,r23,r40} A matched \(Be\  = \ c/c^{*} = c_{\mathit{u0}}\lbrack\eta\rbrack_{u} = {c_{\mathit{l0}}\lbrack\eta\rbrack}_{l}\) therefore requires \(c_{\mathit{u0}} < c_{\mathit{l0}}\). For blended solutions with weight fractions of the high- and low-extensibility stock solutions, \(r_{u}\) and \(r_{l}\  = \ 1\  - \ r_{u}\), and mass concentrations \(c_{u} = r_{u}c_{\mathit{u0}}\) and \(c_{l} = {(1 - r}_{u})c_{\mathit{l0}}\) of the M\textsubscript{wu} and M\textsubscript{wl} polymers that satisfy \(Be\  \leq \ 1\), the blend shear viscosity, \(\eta\) is expected to be approximately

\begin{equation}
\eta\  = \ \eta_{s}\ \left\lbrack 1\  + \ r_{u}c_{\mathit{u0}}\lbrack\eta\rbrack_{u}\  + \ \left( 1\  - \ r_{u} \right)c_{\mathit{l0}}\lbrack\eta\rbrack_{l}\  + \ .\ .\ . \right\rbrack
\tag{1a}\label{eq:1a}
\end{equation}
\begin{equation}
{\eta = \ \eta}_{s}\lbrack 1\  + Be\  + \ .\ .\ .\rbrack
\tag{1b}\label{eq:1b}
\end{equation}
which implies that \ensuremath{\eta} is independent of \emph{L\textsubscript{Eu}} fraction, \(r_{u}\) and depends only on \(Be\  = \ c\lbrack\eta\rbrack\). However, other properties, such as \(\lambda_{E}\), \(\eta_{E}\), or even nonlinear shear rheology, will generally \emph{not match}, as they do not depend solely on unperturbed coil characteristics. We refer to these blends as \emph{extensibility-enriched constant-viscosity (ee-cv)} polymer solutions.

Due to the extremely low-viscosity solvent (water) and no measurable elasticity in torsional rheometry, \emph{ee-cv} solutions differ from the eponymous Boger fluids, the constant-viscosity, elastic fluids,\cite{r41,r42} with shear viscosities of \emph{O}(1 Pa\ensuremath{\cdot}s) (approximately 10\textsuperscript{3} times that of water) and relaxation times of \emph{O}(1 s), making elasticity (\emph{N\textsubscript{1},} \(G'\) and/or \(\lambda\)) measurable on torsional rheometers with standard torque and normal-force transducer resolution.\cite{r43,r44,r45,r46} Jones et al.\cite{r45} classified Boger fluids as Type I or II, with Type I formulated by dissolving high-\emph{M\textsubscript{w}} polymer in highly viscous \emph{molecular} solvents such as maltose syrup or glycerol (aqueous or aqueous-like). Type II Boger fluids are formulated by dissolving a dilute amount of \emph{M\textsubscript{wu}} polymer in a high-viscosity \emph{oligomeric or polymeric} solvent, either an oligomeric melt or a concentrated solution of a lower-\emph{M\textsubscript{w}} polymer in an organic solvent (like kerosene or toluene). The Dontula-Macosko-Scriven (DMS) Boger fluid\cite{r46}, dilute \emph{M\textsubscript{wu}} PEO in a 20-30 wt.\% PEG (Mw \ensuremath{\approx} 8--20 kDa) solution that is widely used to study free-surface flows and instabilities\cite{r46,r47,r48,r49,r50,r51,r52,r53,r54,r55,r56,r57,r58,r59}, is aqueous-like Type I but formulated like Type II, so it belongs to neither class, as noted in Kubinski et al.\cite{r59} Our DoS measurements\cite{r59} also showed that DMS Boger fluids as well as the PEG solution alone exhibit early-stage power-law or plastocapillary (PC) pinching and a measurable \(\lambda_{E}\). The early-stage dynamics are often IC or VC for dilute polymer solutions, though PC pinching\cite{r9,r60,r61,r62,r63,r64} with \emph{n}\textsubscript{e} values distinct from 2/3 (IC) or 1 (VC) has been reported for many shear-thinning fluids and entangled solutions. As the PEG solutions lie at several times their overlap concentration, DMS Boger fluids are high-volume-fraction systems rather than models for dilute solutions in molecular solvents. We offer the \emph{ee-cv} polymer solutions, created by blending dilute solutions in low-viscosity solvents and with a tunable elasticity that is measurable by DoS rheometry, as an alternative to DMS Boger fluids.

The manuscript is organized as follows. The Methods section describes the capillarity-based extensional rheometry of low-viscosity polymer solutions and summarizes artifacts that limit the accuracy of such measurements. Results and Discussion focuses on the shear and extensional rheology of bidisperse \emph{ee-cv} polymer solutions, which avoid the regimes and artifacts of high-volume-fraction solvents. We elucidate the influence of \emph{L\textsubscript{Eu}} fraction on extensional rates before and after the transition to the EC regime and on the \(\eta - c\) and \(\lambda_{E} - c\) relations for two series of aqueous PEO solutions, \emph{extensibility-enriched constant viscosity} or \emph{ee-cv} at 0.5\emph{c\textsuperscript{*}} and \emph{c\textsuperscript{*}}, respectively. The \emph{ee-cv} solutions, with comparable shear viscosity but tunable extensional viscosity, are well-suited for investigating interfacial flows and viscoelastic instabilities.

\section{Materials and Methods}

\textbf{Extensibility-enriched polymer solutions}: Neat aqueous PEO solutions were prepared by slowly dissolving PEO with \emph{M}\textsubscript{w} = \emph{M}\textsubscript{wl} = 600 kDa (kDa = kg/mol) and \emph{M}\textsubscript{wu} = 5000 kDa (Sigma-Aldrich) in deionized water\emph{.} PEO is often sold by viscosity-average molecular weight, \emph{M\textsubscript{v,}} from the Mark-Houwink-Sakurada (MHS) equation, but many studies\cite{r7,r59,r65,r66} report it as the weight-average molecular weight, \emph{M\textsubscript{w}}. We determined the overlap concentrations of the neat solutions from steady shear viscosity measurements (Supplementary Figure SF1): \emph{c}\textsuperscript{*}= 0.18 wt.\% and \emph{c}\textsuperscript{*} = 0.035 wt.\% for PEO 600 kDa and PEO 5000 kDa, respectively. Using the MHS equation {[}\emph{\ensuremath{\eta}}{]} = \emph{KM}\textsuperscript{a}, where \emph{K} = 0.000125 dl/g, \emph{M} is molecular weight in g/mol or Da, and \emph{a} = 0.78 for PEO in water,\cite{r17,r67} we get {[}\emph{\ensuremath{\eta}}{]} of 4 dl/g and 21 dl/g, respectively, implying \emph{c} = \emph{c}\textsuperscript{*} at \(\eta_{sp} = 1\); these estimates match those computed using \emph{c}\textsuperscript{*}= 0.77/{[}\emph{\ensuremath{\eta}}{]}. Stock solutions at \emph{c}/\emph{c}\textsuperscript{*} = 1 (Series I) and \emph{c}/\emph{c\textsuperscript{* }}= 0.5 (Series II) were blended, with a weight fraction \emph{r\textsubscript{u}} (wt.\%) of the M\textsubscript{wu} stock and the balance of the 600 kDa stock. Varying \emph{r\textsubscript{u}} in both series changed the extensibility of the blended solutions without substantially affecting other physical properties. Since PEO is a flexible polymer prone to chain scission,\cite{r68,r69,r70,r71} the stock solutions, and later both \emph{ee-cv} series, were placed on rollers for several days to ensure gentle, homogeneous mixing. Table 1 summarizes the extensibility, molecular weight, and composition variables, including \emph{r}\textsubscript{u}, \emph{c}\textsubscript{u}, \emph{c}\textsubscript{l}, and \emph{c}\textsubscript{b} used in this study.

\begin{table*}[!tp]
\centering
\caption{Extensibility, molecular weight, and composition variables.}\label{tab:1}
\small\setlength{\tabcolsep}{3pt}
\begin{tabular}{@{}
  >{\raggedright\arraybackslash}p{(\textwidth - 2\tabcolsep) * \real{0.1058}}
  >{\raggedright\arraybackslash}p{(\textwidth - 2\tabcolsep) * \real{0.8942}}@{}}
\toprule\noalign{}
\begin{minipage}[b]{\linewidth}\raggedright
\textbf{Symbol}
\end{minipage} & \begin{minipage}[b]{\linewidth}\raggedright
\textbf{Definition}
\end{minipage} \\
\midrule\noalign{}
\bottomrule\noalign{}
\emph{L}\textsubscript{Eu} & Ultrahigh extensibility of the high-molecular-weight (5000 kDa) component \\
\emph{L}\textsubscript{Ei} & Extensibility of chains of species \emph{i} in a polydisperse sample \\
\emph{M}\textsubscript{wu} & Ultrahigh weight-average molecular weight (5000 kDa PEO) \\
\emph{M}\textsubscript{wl} & Lower weight-average molecular weight (600 kDa PEO) \\
\emph{r}\textsubscript{u} & Mass fraction of the L\textsubscript{Eu} stock solution in the blend. For m\textsubscript{\textit{u0}} and m\textsubscript{\textit{l0}} as masses of the two stock solutions, \emph{r\textsubscript{u}} = \emph{m\textsubscript{\textit{u0}}} / (\emph{m\textsubscript{\textit{u0}}}+ m\textsubscript{\textit{l0}}), with 0 \ensuremath{\leq} \emph{r\textsubscript{u}} \ensuremath{\leq} 1. The values are quoted as percentages, 100r\textsubscript{u} (e.g., r\textsubscript{u} = 0.5\%). \\
\emph{r}\textsubscript{l} & Mass fraction of the 600 kDa stock solution in a blend, 1 - \emph{r}\textsubscript{u} \\
\emph{c}\textsubscript{\textit{u0}}, \emph{c}\textsubscript{\textit{l0}} & Concentrations of the 5000 kDa and 600 kDa stock solutions, prepared at the same overlap ratio, so that \emph{c\textsubscript{\textit{u0}}} = Be\ensuremath{\cdot}c\emph{\textsubscript{u} and c\textsubscript{\textit{l0}} = Be\ensuremath{\cdot}c}\textsubscript{l} (Be = 0.5 or 1). \\
\emph{c}\textsubscript{u} & Concentration of the 5000 kDa PEO in the blend, c\textsubscript{u} = r\textsubscript{u} c\textsubscript{\textit{u0}} (wt.\% or ppm by weight) \\
\emph{c\textsubscript{l}} & Concentration of the 600 kDa PEO in the blend, c\textsubscript{l} = r\textsubscript{l} c\textsubscript{\textit{l0}} (wt.\% or ppm by weight) \\
\emph{c}\textsubscript{b} & Total polymer concentration in the blend, \emph{c\textsubscript{b}} = \emph{c}\textsubscript{u} + \emph{c}\textsubscript{l} = Be{[}r\textsubscript{u} c\emph{\textsubscript{u} + (1 -} r\textsubscript{u}\emph{)c}\textsubscript{l}{]}. It decreases with r\textsubscript{u} because c\emph{\textsubscript{u} \textless{} c}\textsubscript{l}. \\
\end{tabular}
\end{table*}

\textbf{Characterization of shear and extensional rheology.} Shear rheology was characterized using a concentric cylinder (double gap) Couette cell on an Anton Paar MCR 302 rheometer (torque range, 10\textsuperscript{-5} to 100 mN\ensuremath{\cdot}m) at 25 \textdegree{}C with a Peltier element. The steady shear viscosity, \(\eta(\dot{\gamma})\), was obtained from the shear stress, \ensuremath{\tau}\textsubscript{12}, measured at imposed shear rates, \(\dot{\gamma}\ \)= 0.01-10\textsuperscript{3} s\textsuperscript{-1}. We characterized pinching dynamics, elasticity, and extensional rheology using dripping-onto-substrate (DoS) rheometry. We dispensed a finite fluid volume (V\textsubscript{\textit{0}}) at a low, fixed flow rate (\emph{Q} = 0.02 mL/min) through a stainless-steel nozzle (outer diameter, 2\emph{R}\textsubscript{\textit{0}} = 1.828 mm) positioned at a fixed height (\emph{H}/2\emph{R}\textsubscript{\textit{0}} \ensuremath{\approx} 3) above a partially wetting substrate. We recorded the pinching neck of the resulting hourglass-shaped liquid bridge with a high-speed camera (Fastcam SA3) fitted with a Nikkor 3.1\ensuremath{\times} zoom lens (18-25 mm) and an additional macro lens, using a light source and diffuser for illumination. The image resolution was 2.65\ensuremath{\mu}m/pixel, and the frame rate was 19,000 frames per second. We analyzed the DoS videos with custom MATLAB code that extracts the minimum neck radius from binarized images as a function of time, \emph{R}(\emph{t}).

\textbf{Capillarity-driven pinching dynamics \& DoS rheometry:} The heuristic protocol of forming a step-stretched liquid bridge between a finger and thumb (``digital rheometry'') to determine stringiness\cite{r12,r72} is emulated by devices like CaBER (capillary breakup extensional rheometer).\cite{r27,r28,r73} In 2005, McKinley\cite{r12} reviewed capillarity-driven pinching studies, describing experiments mostly focused on \emph{Oh} \textgreater{} 1 (or \(\eta > 50\ \text{mPa\ensuremath{\cdot}s}\)) carried out using step-stretched bridges (e.g., CaBER). Characterizing the extensional rheology of low-viscosity dilute solutions (\emph{Oh} \textless{} 1 or \(\eta < 50\ \text{mPa\ensuremath{\cdot}s}\)) was long considered challenging. Since McKinley's review,\cite{r12} visualization and analysis of pinching necks formed by jetting,\cite{r1,r4,r5} dripping,\cite{r6,r7,r8,r24} and dripping-onto-substrate (DoS)\cite{r9,r13,r14,r17} have been used to characterize complex fluids down to water-like viscosities. Variants of the stretched-bridge configuration were also introduced: a slow retraction mode (SRM) on CaBER\cite{r74,r75} and a fast, symmetric two-plate stretch on the Trimaster.\cite{r18,r19} In both modes, the initial strain and neck shape of the forcibly stretched bridge affect early- and late-stage pinching, including the transition into the EC regime.\cite{r18,r28,r74,r75,r76,r77}

Since 2015,\cite{r17} DoS rheometry has emerged as the preferred technique because it is simple and cost-effective to build and applies to a wide range of complex fluids. Dinic et al. \cite{r9,r14,r15,r16,r17} developed the DoS protocols to investigate a finite fluid volume (\emph{V}\textsubscript{\textit{0}}) released gently from a nozzle smaller than the capillary length, with \emph{V}\textsubscript{\textit{0}} below the volume at which gravity exceeds capillarity (Tate's law for measuring surface tension), and an aspect ratio H/2\emph{R\textsubscript{\textit{0}}} \textless3 between the nozzle and a partially wetting or pinned substrate. Recently, Warwaruk et al. \cite{r78} misattributed the first illustration of DoS rheometry to a 2011 paper by Bazilevsky et al.\cite{r79}, which shows an image sequence (but no \emph{R}-\emph{t} data or analysis) of a filament formed by a drop falling onto a surface about 10 mm below (aspect ratio \ensuremath{\approx} 10). Thus, Bazilevsky et al.\cite{r79} describe a dripping-into-air configuration in which gravity drives neck formation, whereas in DoS, gravity effects are minimized, and spreading of the drop on a partially wetting substrate creates a self-thinning neck.\cite{r9,r13,r14,r15,r16,r17,r40,r60,r78,r80,r81} The DoS protocols facilitate characterization of low-viscosity polymer fluids and dilute emulsions that exhibit the IC regime and IC-EC transitions.\cite{r15,r17,r40,r81} CaBER, Trimaster, or Filament Stretching Extensional Rheometry (FiSER), which impose a forced stretch, cannot capture such fast pinching.\cite{r9,r13,r14,r15,r16,r17,r18,r19} Lastly, DoS rheometry captures the VC regime that precedes the EC regime for fluids with Oh \textgreater{} 1, as well as the PC regime and PC-EC transition for entangled polymer solutions.\cite{r59,r60}

Like shear rheometry, extensional rheometry requires careful sample preparation, loading, and analysis. Pinned contact lines in CaBER and Trimaster, or partial wetting at the lower substrate in DoS, are necessary to avoid wetting-driven flows, whereas plate or nozzle sizes below the capillary length are needed to prevent gravity-driven flows.\cite{r17,r19,r78,r81,r82,r83} Warwaruk et al. listed practical guidelines for DoS rheometry\cite{r78} and reiterated, as several recent studies have,\cite{r84,r85} that the initial diameter, aspect ratio, reservoir shape of the stretched bridge, and gravity influence accuracy, even for Newtonian fluids. Gaillard \emph{et al.}\cite{r55} reported that their\({\ \lambda}_{E}\) values increase with CaBER plate and DoS nozzle diameter, using 2\emph{R\textsubscript{\textit{0}}}=2-25 mm (Bond number, \emph{Bo} = \emph{\ensuremath{\rho}gR}\textsubscript{\textit{0}}\textsuperscript{2}/\ensuremath{\Gamma} \textasciitilde0.16-25), far beyond the \emph{R}\textsubscript{\textit{0}} and Bo typical of CaBER or DoS. Gravity likely contributes to this size dependence: when R\textsubscript{\textit{0}} exceeds the capillary length, l\textsubscript{c} = (\ensuremath{\Gamma}/\ensuremath{\rho}g)\textsuperscript{1/2} \ensuremath{\approx} 2.4--2.7 mm for aqueous solutions (Bo \textgreater{} 1), gravity alters the liquid-bridge shape, end-drop asymmetry and deformation history and, for Oh \textgreater{} 1, the pre-stretch before the EC regime. Gravity enhances reservoir and wetting artifacts, even though the final thinning remains capillary-driven.\cite{r7,r12,r78,r81,r82,r83,r84,r85} Further, Gaillard \emph{et al.}\cite{r55} formulated three solutions: ``PEO\textsubscript{aq}'', an aqueous solution (4000 kDa, 500 ppm or \emph{c}/\emph{c}\textsuperscript{*}=1.86), ``PEO\textsubscript{visc}'', a DMS Boger fluid with 25 ppm of 4000 kDa PEO in a 30 wt.\% aqueous solution of PEG 20 kDa; and a ``semi-dilute HPAM'' in 1\% NaCl, with \(\eta_{\mathit{0}}\)\textasciitilde15 mPa\ensuremath{\cdot}s and \(\eta_{p}\)\textasciitilde14 mPa\ensuremath{\cdot}s. For ``PEO\textsubscript{visc}'', \(\eta_{\mathit{0}}\) \textasciitilde248 mPa\ensuremath{\cdot}s but only \(\eta_{p}\) \textasciitilde3.3 mPa\ensuremath{\cdot}s; the rest comes from the PEG solution (\ensuremath{\approx}12\emph{c}\textsuperscript{*}) that is crowded and weakly entangled. None of the three is a dilute polymer solution in a molecular solvent, although these authors\cite{r55,r56} and others\cite{r57,r58} have compared such data with theory for dilute solutions, both treating the PEG solution as a Newtonian solvent. Lastly, ultrahigh-M\textsubscript{w}, high-viscosity, non-dilute polymer solutions are susceptible to chain scission under the high deformation rates that arise during mixing or sample transfer\cite{r71,r77}. As in shear, evaporation can cause artifacts in volatile solvents, especially if a skin forms.\cite{r86,r87} These could affect Type II and DMS Boger fluids, but are negligible for dilute aqueous solutions, and closed-cell studies reduce their impact on the pinching rate.\cite{r7,r88,r89} For this study, we formulated unentangled \emph{ee-cv} polymer solutions and used a typical nozzle size (radius \textless{} capillary length), because the \(\lambda_{E}\) values of unentangled polymer solutions agree across CaBER, DoS, dripping, and jetting when bridges are axisymmetric, aspect ratios are typical, Bo is low, and samples are mixed slowly and gently to avoid chain scission and provide full dissolution.\cite{r4,r5,r6,r7,r8,r9,r13,r14,r15,r16,r17,r18,r19,r20,r25,r38,r39,r40,r65,r66,r75,r82,r88,r89,r90,r91,r92,r93,r94}

\section{Results and Discussion}

\textbf{Shear viscosity of extensibility-enriched (ee) polymer solutions.} Figure 1 plots the absolute concentration \emph{c\textsubscript{u}} of \emph{L\textsubscript{Eu}} polymer in the blended solution, which increases linearly with \emph{r\textsubscript{u}} as \emph{c\textsubscript{u}} = \emph{r\textsubscript{u}c\textsubscript{\textit{u0}}} (Table 1). However, because the overlap concentration, \emph{c\textsuperscript{*}} for the \emph{M\textsubscript{wu}} or \emph{L\textsubscript{Eu}} polymer, is lower, the net polymer concentration in the \emph{ee-cv} blend, \emph{c\textsubscript{b}} = \emph{c\textsubscript{u}} + \emph{c\textsubscript{l}} decreases as \emph{r\textsubscript{u}} increases (Figure 1b).

\begin{figure*}[!tp]
\centering
\includegraphics[width=0.94\textwidth]{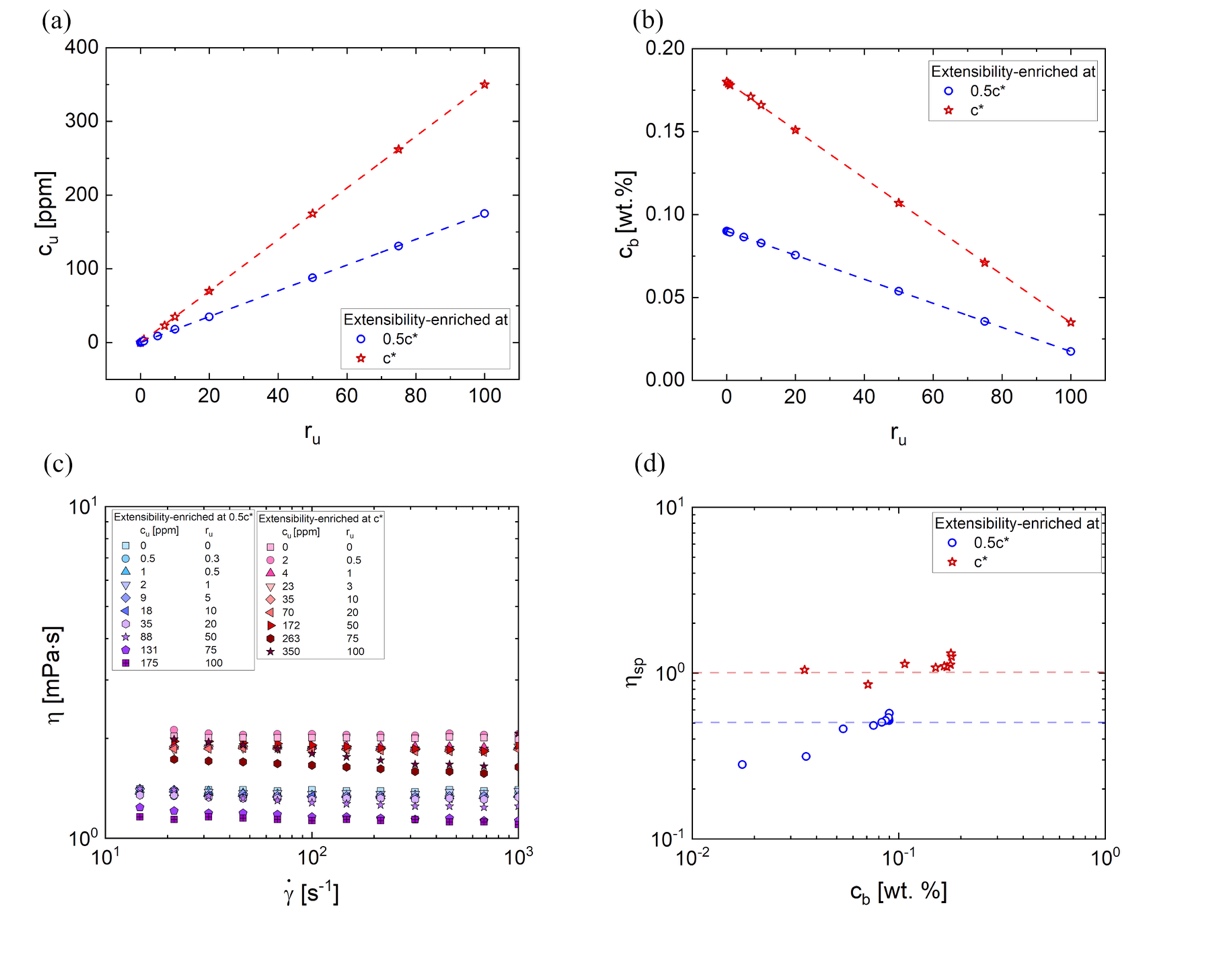}
\caption{Concentrations and viscosities of the extensibility-enriched constant viscosity (\emph{ee-cv}) solutions. (a) The concentration of the \emph{L}\textsubscript{Eu} component, \emph{c}\textsubscript{u} (in ppm), increases with \emph{r\textsubscript{u,}} the weight percent of the blend contributed by the 5000 kDa PEO stock solution. (b) The total polymer concentration \emph{c}\textsubscript{b} is plotted against \emph{r\textsubscript{u}}. As less of the \emph{M\textsubscript{wu}} or \emph{L}\textsubscript{Eu} polymer is needed to match the shear viscosity, \emph{c}\textsubscript{b} decreases as \emph{r\textsubscript{u }}increases. (c) Shear viscosity vs shear rate for the \emph{ee-cv} solutions at 0.5\emph{c}\textsuperscript{*} and \emph{c}\textsuperscript{*}. (d) The specific viscosity of the \emph{ee-cv} solutions as a function of \emph{c\textsubscript{b}}, the blended polymer concentration. The dashed lines mark the specific viscosity values of the neat solutions of PEO 600 kDa at 0.5\emph{c}\textsuperscript{*} and \emph{c}\textsuperscript{*}.}
\label{fig:1}
\end{figure*}

Figure 1c shows that the steady shear viscosity of the two series of \emph{ee-cv} polymer solutions was independent of shear rate over the range 10-10\textsuperscript{3} s\textsuperscript{-1}. Although the shear viscosities of the neat solutions do not match precisely, the datasets for the blended solutions, Series I (\emph{ee-cv} at \emph{c}\textsuperscript{*}) and Series II (\emph{ee-cv} at 0.5\emph{c}\textsuperscript{*}), cluster at nearly 2 \(\text{mPa\ensuremath{\cdot}s}\) and 1.5 \(\text{mPa\ensuremath{\cdot}s}\), respectively. The corresponding specific viscosities \(\eta_{sp} = {(\eta}_{\mathit{0}} - \eta_{s})/\eta_{s}\) for the two series are \ensuremath{\eta}\textsubscript{sp} \(\approx\)1 and \ensuremath{\eta}\textsubscript{sp} \(\approx\) 0.5, respectively (Figure 1d). Zimm estimates, \ensuremath{\lambda}\textsubscript{Z} = 0.463{[}\ensuremath{\eta}{]}M\ensuremath{\eta}s/(RT), give \ensuremath{\lambda}\textsubscript{Z} \ensuremath{\approx} 0.04 ms for the 600 kDa and \ensuremath{\approx} 1.7 ms for the 5000 kDa PEO in water, so the shear measurements correspond to Wi = \ensuremath{\lambda}\textsubscript{Z}\ensuremath{\dot{\gamma}} \textless{} 1 for the 600 kDa chains at all rates and for the 5000 kDa chains up to \ensuremath{\dot{\gamma}} \ensuremath{\approx} 500 s\textsuperscript{-1}, reaching Wi \ensuremath{\approx} 2 only at 10\textsuperscript{3} s\textsuperscript{-1}, where no shear thinning is observed (Figure 1c). The blending rule (Equation 1), which holds in the linear regime, is therefore used only to match the low-rate shear viscosity, whereas the pinching experiments probe the strongly nonlinear, stretched-chain response.

\textbf{Pinching dynamics of the \emph{ee-cv} polymer solutions}. Figure 2 shows the DoS setup and six representative image sequences for Series I (\emph{ee-cv} at \emph{c\textsuperscript{*}}). The time step between frames, \(\Delta t\), is listed for each row. The first row, for a 0.18 wt.\% 600 kDa PEO solution (\emph{r\textsubscript{u}} = 0) with \(\Delta t\) = 3 ms, shows a slender cylindrical filament due to elastocapillary (EC) pinching. Images in the second row (\emph{r\textsubscript{u}} = 0.5 \%) show that even a minute \emph{L\textsubscript{Eu}} fraction delays breakup and prolongs the filament lifespan (here \(\Delta t\) = 4 ms). The middle snapshot shows a conical neck associated with the IC regime, and the last image shows the EC regime with the cylindrical filament. As \emph{r\textsubscript{u}} increases further to 10\%, pinching slows considerably (\(\Delta t\) = 22 ms) and the filament lifespan, \emph{t\textsubscript{f}}, increases significantly despite the small amount of \emph{L\textsubscript{Eu}} polymer (\emph{c\textsubscript{u}} = 35 ppm).

Increasing \emph{r\textsubscript{u}} or the \emph{M}\textsubscript{wu} (higher \emph{L\textsubscript{Eu}}) fraction also leads to beads-on-a-string (BOAS) formation in the late stages of pinching. Figure 2 shows that the time elapsed before bead formation, \emph{t\textsubscript{b}}, increases with \emph{r\textsubscript{u}} or \emph{c\textsubscript{u}} or the \emph{L\textsubscript{Eu}} fraction. BOAS formation has been variously attributed to an iterated stretching instability predicted for viscoelastic jets\cite{r95} (observed experimentally in dilute solutions of highly extensible PEO\cite{r91,r92}), inertia in low-Oh viscoelastic fluids,\cite{r26,r72} or phase separation of strongly stretched chains and unstretched coils.\cite{r96,r97,r98} For low-viscosity solutions (\emph{Oh} \ensuremath{\ll} 1) such as those studied here, inertia is required for bead formation, whereas iterated stretching and flow-induced phase separation can produce additional, smaller beads at late stages. In fiber spinning, \emph{r\textsubscript{u}} or \emph{c\textsubscript{u}} or the \emph{L\textsubscript{Eu}} fraction drives the transition from beads to beaded fibers to continuous fibers; the BOAS observed here at intermediate \emph{L}\textsubscript{Eu} fractions may correspond to the beaded-fiber window, before elasticity or solvent evaporation suppresses bead formation.\cite{r10,r36,r37,r88}

\begin{figure*}[!tp]
\centering
\includegraphics[width=0.94\textwidth]{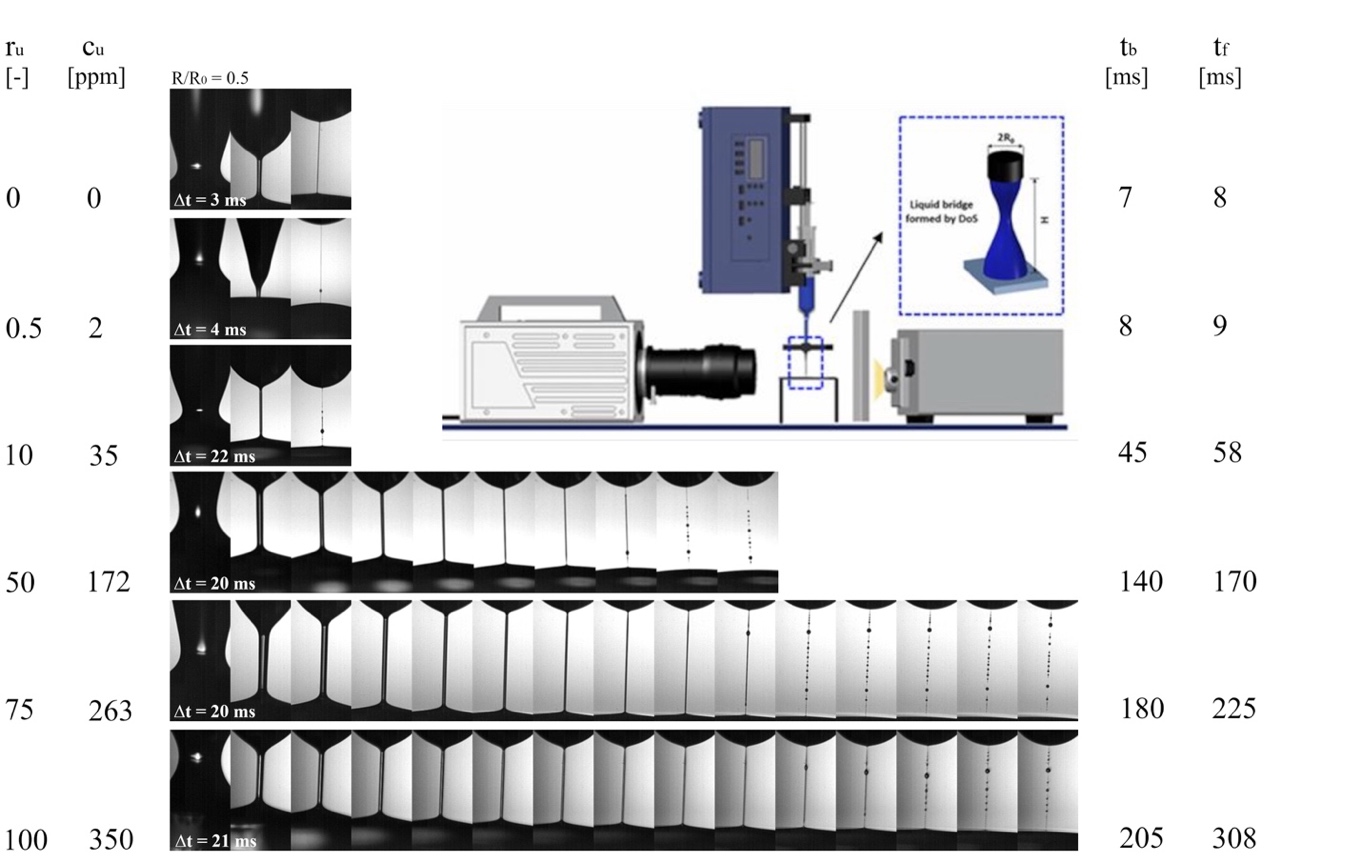}
\caption{Dripping-onto-substrate (DoS) rheometry: set-up and image sequences. The schematic shows a high-speed imaging camera recording and visualizing the pinching neck formed between the nozzle and a sessile drop. Image sequences for the \emph{ee-cv} at \emph{c}\textsuperscript{*} solutions show that increasing \emph{r\textsubscript{u}}, \emph{c\textsubscript{u}}\textsubscript{,} and \emph{L\textsubscript{Eu }}leads to a progressively longer filament lifespan, \emph{t\textsubscript{f}} and a longer elapsed time, \emph{t\textsubscript{b},} before the beads-on-a-string (BOAS) structures form.}
\label{fig:2}
\end{figure*}

Figure 3 shows the evolution of the scaled filament radius, \emph{R}/\emph{R}\textsubscript{\textit{0}}, measured by DoS rheometry for the two solution series \emph{ee-cv} at 0.5\emph{c\textsuperscript{*}} and \emph{c\textsuperscript{*}}. Despite nearly constant shear viscosity (Figure 3, insets), density, and surface tension, the polymer solutions exhibit a distinct increase in filament lifespan, \emph{t\textsubscript{f}}, as the \emph{L\textsubscript{Eu}} fraction increases. The corresponding data for neat 5000 kDa PEO solutions are in the Supplementary Information. The radius evolution data for all solutions exhibit a similar initial inertiocapillary (IC) pinching regime, described by Equation 2:

\begin{equation}
\frac{R(t)}{R_{\mathit{0}}} = X_{ic}\left( \frac{\Gamma}{{\rho R}_{\mathit{0}}^{3}} \right)^{\frac{1}{3}}\left( t_{p} - t \right)^{\frac{2}{3}}
\tag{2}\label{eq:2}
\end{equation}
Here, \emph{X\textsubscript{ic}} \textasciitilde{} O(1), and the IC or Rayleigh time \(t_{ic} = \left( {\rho R}_{\mathit{0}}^{3}/\Gamma \right)^{1/2}\) sets the pinching rate and is independent of viscous or elastic effects. In Equation 2, \emph{t}\textsubscript{p} equals \emph{t}\textsubscript{f}, the filament lifespan, for low-viscosity fluids that exhibit only the IC regime. For polymer solutions, \emph{t}\textsubscript{p} represents a fictitious time at which the IC regime would end if the subsequent VC or EC regimes were absent. An IC-VC transition occurs for Newtonian liquids if the neck radius falls below the Ohnesorge length, \(l_{Oh} = \eta^{2}/\rho\Gamma\) during pinching, as detailed in a recent perspective and the references therein.\cite{r33,r34} For the \emph{ee-cv} solutions used in this study, the IC-VC transition size lies well below the setup's optical resolution. Instead, a sharp transition from the IC power-law regime to the EC regime occurs at a radius \emph{R}\textsubscript{c} and time \emph{t} = \emph{t\textsubscript{c}}.

The EC regime follows an exponential decay captured by Equation 3:

\begin{equation}
\frac{R(t)}{R_{\mathit{0}}} = \frac{R_{c}}{R_{\mathit{0}}}\exp\left( - \frac{t - t_{c}}{3\lambda_{E}} \right)
\tag{3}\label{eq:3}
\end{equation}
The dashed lines in Figure 3 are fits to the EC regime, which appears linear on the semi-log plot. Here, we use the transition-point coordinates (\emph{R\textsubscript{c}}, \emph{t\textsubscript{c}}) in Equation 3, following our previous studies\cite{r15,r19,r40} and Tirtaatmadja et al.\cite{r7}. The Entov-Hinch analysis and its analogs\cite{r12,r27,r28,r35} use the Oldroyd-B model to suggest that the transition at \({R_{c}/R_{\mathit{0}} = \left( G_{E}R_{\mathit{0}}/2\Gamma \right)}^{1/3}\) depends on the solution modulus, \emph{G} (or \(G_{E} = G\)), with \emph{t}\textsubscript{c} = 0, and predict shear and extensional relaxation times match or \(\lambda = \lambda_{E}\). However, DoS, CaBER, dripping, and jetting studies of many polymer solutions, including PEO, yield \(G_{E} \neq G\) and \(\lambda_{E} \neq \lambda\), i.e., values different from those obtained in shear, implying that polymers strongly stretched in pinching extensional flows set the timescales.\cite{r3,r4,r5,r6,r7,r8,r9,r13,r14,r15,r16,r17,r18,r19,r20,r28,r40,r59,r60,r65,r66,r74,r80,r90,r99,r100,r101,r102} Previous studies treat \(\lambda_{E}\) as a representative timescale of a relaxation spectrum that, in practice, is dominated by the longest mode.\cite{r3,r13,r28,r35,r103} A constant \(\dot{\varepsilon}\) implies an exponential decay in radius; linking it to the elastocapillary balance requires a constitutive model (e.g., Oldroyd-B, Giesekus, FENE variants, or PTT).\cite{r3,r7,r12,r26,r27,r28,r66,r78,r81,r103,r104,r105,r106} Comparing \emph{R\textsubscript{c}} across different parameters, such as nozzle or plate size, for fixed macromolecular properties can reveal deformation-history effects, considered as a pre-stretch factor or system-size effect\cite{r24,r28,r35,r57}.

\begin{figure*}[!tp]
\centering
\includegraphics[width=0.94\textwidth]{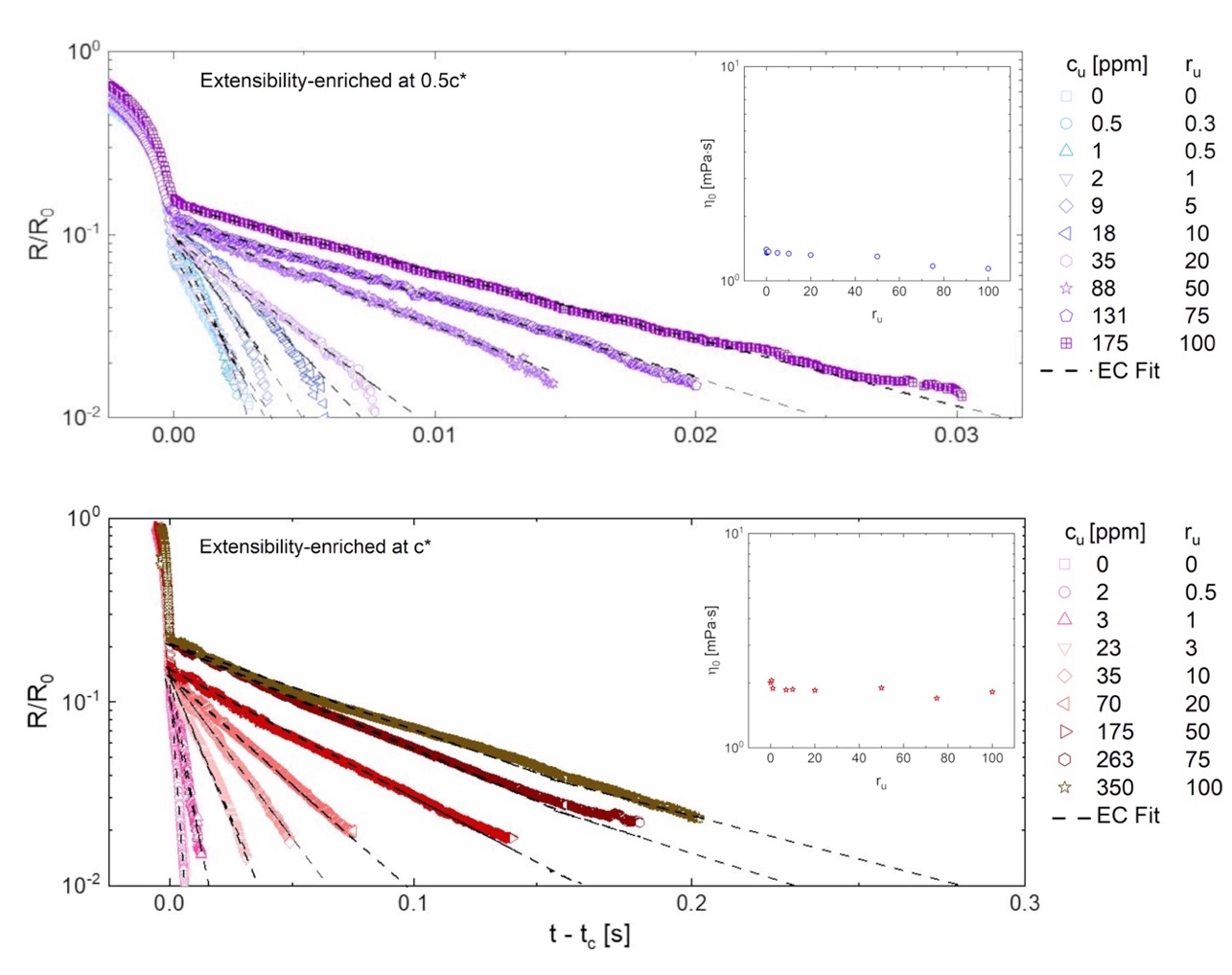}
\caption{Radius evolution for pinching necks of extensibility-enriched PEO solutions. Semi-log plots show the variation in scaled radius \emph{R}/\emph{R}\textsubscript{\textit{0}} with elastocapillary elapsed time \emph{t}-\emph{t}\textsubscript{c} for extensibility-enriched solutions at 0.5\emph{c}\textsuperscript{*} and \emph{c}\textsuperscript{*}, respectively. The insets show that the zero-shear viscosity is nearly constant with respect to \emph{r}\textsubscript{u}, the fraction of the higher-\emph{M\textsubscript{w}}, \emph{L}\textsubscript{Eu} component. All solutions display an IC regime followed by EC pinching, and increasing \emph{r\textsubscript{u}} or \emph{c\textsubscript{u}} progressively delays pinch-off.}
\label{fig:3}
\end{figure*}

A terminal viscoelastocapillary (TVEC) regime, with a linear decrease in radius over time, can follow the EC regime.\cite{r12,r15,r35,r40,r60,r73,r81} A constant pinching speed, determined by the ratio of surface tension and a steady terminal extensional viscosity \(\eta_{E}^{\infty\ }\) (independent of \(\dot{\varepsilon}\) and the Hencky strain, \(\varepsilon_{H} = 2\ \ln{(R_{\mathit{0}}/R(t))}\ \)) is observed for \(c_{u} \leq 35\) ppm in the series at 0.5\emph{c}\textsuperscript{*}. However, the \emph{R}-\emph{t} plots for the series at \emph{c}\textsuperscript{*} (lower plot) and the PEO solutions with \emph{M}\textsubscript{w} = 5000 kDa show that BOAS structures limit the minimum measurable radius (Supplementary Information).

\textbf{Apparent extensional viscosity and filament lifespan of the \emph{ee-cv} polymer solutions}. Figure 4a plots the transient extensional viscosity, \emph{\ensuremath{\eta}}\textsubscript{E}, estimated from the ratio of capillary stress to extension rate, \(\dot{\varepsilon}\)as a function of Hencky strain, \(\varepsilon_{H}\) for \emph{ee-cv} solutions at 0.5\emph{c}\textsuperscript{*}. The value of \emph{\ensuremath{\eta}}\textsubscript{E} increases progressively with \emph{r\textsubscript{u}} or \emph{c\textsubscript{u}}, showing a strong influence of the \emph{L}\textsubscript{Eu} fraction. The extensional rate attains a constant value \({\dot{\varepsilon}}_{EC} =\)2/(3\emph{\ensuremath{\lambda}}\textsubscript{E}) during the EC regime within the pinching neck, but the capillary stress and Hencky strain increase continuously. Each solution undergoes EC pinching at a different rate, but the apparent Weissenberg number \emph{Wi} =\({\dot{\varepsilon}}_{EC}\lambda_{E}\)=2/3 is constant. Figure 4a shows that for \(c_{u} \leq 35\) ppm in the series at 0.5\emph{c}\textsuperscript{*}, the apparent extensional viscosity plateaus at high Hencky strain, yielding a steady, terminal extensional viscosity, \(\eta_{E}^{\infty}\). The FENE-P analysis suggests that the EC regime can transition to a TVEC regime due to finite extensibility.\cite{r12,r40,r73} In this model, \(\eta_{E}^{\infty}\) is defined as \(\eta_{E,\ FP}^{\infty} = {3\eta}_{s} + 2\eta_{p}L_{E}^{2}\). The polymer contribution to \(\eta_{E,\ FP}^{\infty}\) thus scales as \(2\eta_{p}L_{E}^{2} \propto n_{p}\eta_{s}R_{\max}^{2}\ R_{\mathit{0}}\), which is smaller than the simplest estimate \(n_{p}\eta_{s}R_{\max}^{3}/\ln(R_{\max}/d_{K})\) for fully stretched chains treated as rigid rods\cite{r107,r108} whose hydrodynamic diameter scales with the Kuhn segment diameter, \emph{d\textsubscript{K}} (within the logarithmic term).

For a dilute solution of polydisperse flexible polymers, where \emph{L\textsubscript{Ei}} is the extensibility of chains of species \emph{i,} molecular weight, \emph{M\textsubscript{i,}} and degree of overlap \(c_{i}\lbrack\eta\rbrack_{i}\), Palangetic et al.\cite{r36} used the FENE-P model to argue that\(\ \eta_{E}^{\infty} \approx \sum_{i}^{}{2\eta_{s}c_{i}\lbrack\eta\rbrack_{i}}L_{Ei}^{2}\), neglecting the much smaller solvent contribution. The authors used this expression to define an extensibility-averaged molecular weight, \emph{M\textsubscript{L}}, and determine an \emph{M\textsubscript{L}}-\emph{c} criterion for spinnability. Here, we suggest an alternative approach that does not require measuring the molecular weight distribution or computing \emph{M\textsubscript{L}}. Using the Berry number, \({Be_{i} = c}_{i}\lbrack\eta\rbrack_{i}\), and considering the ratio \(\eta_{E}^{\infty}/\eta_{s} \approx \sum_{i}^{}{2Be_{i}}L_{Ei}^{2}\), we find that, for extensibility-enriched solutions with a matched degree of overlap, \emph{Be} = 0.5 implies \(\eta_{E}^{\infty}/\eta_{s} \approx \sum_{i}^{}L_{Ei}^{2}\) (or at \emph{Be} = 1, \(\eta_{E}^{\infty}/\eta_{s} \approx \sum_{i}^{}{2L_{Ei}^{2}}\)). Thus, the ratio \(\eta_{E}^{\infty}/\eta_{s}\) captures the influence of extensibility, weighted most heavily by the \emph{L\textsubscript{Eu}} fraction, with simpler expressions possible for blends made at similar \emph{Be}.

\begin{figure*}[!tp]
\centering
\includegraphics[width=0.94\textwidth]{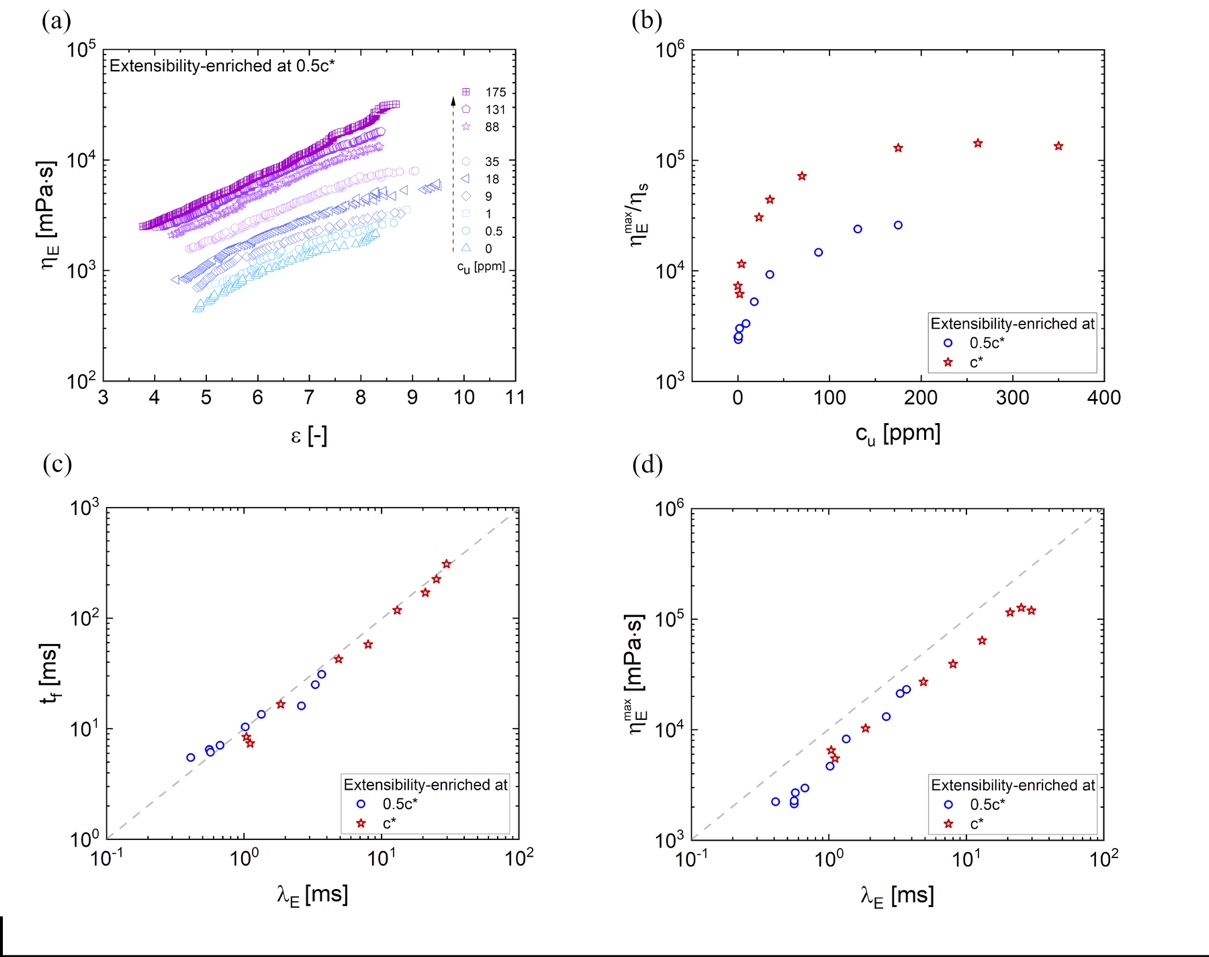}
\caption{Extensional viscosity variation in the \emph{ee-cv} polymer solutions. (a) Transient extensional viscosity determined from the EC pinching regime for solutions \emph{ee-cv} at 0.5\emph{c\textsuperscript{*}}. (b) The ratio of the maximum extensional viscosity to the solvent viscosity increases by an order of magnitude upon adding \textless{} 100 ppm of 5000 kDa PEO for both \emph{ee-cv} solution series. (c) Filament lifespan, \emph{t\textsubscript{f}} is directly correlated with \(\lambda_{E}\). (d) The maximum value of extensional viscosity, \(\eta_{E}^{\max}\) measured in the EC pinching regime, is linearly correlated with \(\lambda_{E}\).}
\label{fig:4}
\end{figure*}

As not all datasets in Figure 4a show the TVEC plateau, we compute \(\eta_{E}^{\max}/\eta_{s}\) as the ratio of the maximum measurable extensional viscosity, \(\eta_{E}^{\max}\), to the solvent shear viscosity, \(\eta_{s}\). Anticipating that \({\eta_{E}^{\max}/\eta_{s} \leq \eta}_{E}^{\infty}/\eta_{s}\), we plot \(\eta_{E}^{\max}/\eta_{s}\) vs \emph{c\textsubscript{u}} in Figure 4b, highlighting the dramatic influence of even a small fraction of the \emph{L\textsubscript{Eu}} component. Moreover, \(\eta_{E}^{\varepsilon_{H} = 8}/\eta_{s}\) and \(\eta_{E}^{\max}/\eta_{s}\) show similar trends and magnitudes (supplementary document). The plots also include \(\eta_{E}^{\infty}/\eta_{s}\) data obtained for \(c_{u} \leq 35\) ppm in the series at 0.5\emph{c}\textsuperscript{*}; these follow the same trends, as expected, because the transient extensional viscosity in the EC regime is governed by the same stretched-chain dynamics that determine \(\eta_{E}^{\infty}/\eta_{s}\).

The filament lifespan, \emph{t}\textsubscript{f,} increases with \emph{r}\textsubscript{u} or \emph{c}\textsubscript{u}, and Figure 4c shows that \emph{t}\textsubscript{f} is linearly correlated with \(\lambda_{E}\), emphasizing the EC regime's pronounced contribution to delayed pinching, perceived stringiness, and ultimately, processability. The \emph{t}\textsubscript{f} is roughly 10 times \(\lambda_{E}\). Finally, Figure 4d shows that the \(\eta_{E}^{\max}\) and \(\lambda_{E}\) values are likewise correlated for all solutions in Series I and II, echoing the findings of Stelter et al.\cite{r73} although they plotted the terminal, steady extensional viscosity \(\eta_{E}^{\infty}\) for unentangled polymer solutions. Thus, \(\eta_{E}^{\infty}/\eta_{s} \approx \sum_{i}^{}{2Be_{i}}L_{Ei}^{2}\) implies that a weighted contribution of macromolecular extensibility dictates the measured increase in \(\lambda_{E}\). A linear relationship between \emph{t}\textsubscript{f} and \(\eta_{E}^{\max}\) is also observed. Treating the samples as monodisperse with M\textsubscript{w} = 600 kDa and 5000 kDa gives \emph{L\textsubscript{El}}\textsuperscript{2} \ensuremath{\approx} 2400 and \emph{L\textsubscript{Eu}}\textsuperscript{2} \ensuremath{\approx} 14000, respectively, so that \(\eta_{E}^{\max}\) of the L\textsubscript{Eu} polymer solution would be expected to be at least six times larger at \emph{c\textsuperscript{*}}. The measured \(\eta_{E}^{\max}\ \)ratio, \ensuremath{\approx} 20, implies that a higher-extensibility fraction contributes, consistent with a broad molecular weight distribution of the 5000 kDa PEO. At comparable shear viscosity, the two-order-of-magnitude variation in \(\eta_{E}^{\max}\) highlights how strongly stretched-chain size and dynamics control the terminal-stage pinching and processability.

\textbf{Inertiocapillary to elastocapillary (IC-EC) transition and the impact of} \emph{L\textsubscript{Eu}} \textbf{fraction.} The data for extension rate, \(\dot{\varepsilon}\) vs \emph{t}-\emph{t}\textsubscript{c}, shown in Figures 5a and 5b for five representative samples each of \emph{ee-cv} at 0.5\emph{c\textsuperscript{*}} and \emph{c\textsuperscript{*}} show a sharp IC-EC transition. Using radius evolution data, the extension rate \(\dot{\varepsilon} = - 2\dot{R}/R\) is computed as \({\dot{\varepsilon}}_{IC} = \frac{4}{3}\left( t_{p} - t \right)^{- 1}\) for the IC regime and as \({\dot{\varepsilon}}_{VC} = 2\left( t_{p} - t \right)^{- 1}\) for VC pinching. In Figure 5a, the \(\dot{\varepsilon}\) for the IC regime computed for \emph{ee-cv} polymer solutions at 0.5\emph{c\textsuperscript{*}} rises rapidly; once viscoelastic stresses become comparable to capillary stresses, the rate falls from an apparent peak, the critical extension rate \({\dot{\varepsilon}}_{c}\), to a lower, constant value, \({\dot{\varepsilon}}_{EC}\), that persists throughout EC pinching. Figure 5b shows a similar rise of \(\dot{\varepsilon}\) in the IC regime up to \({\dot{\varepsilon}}_{c}\), followed by a decrease to a lower constant value, \({\dot{\varepsilon}}_{EC}\), for \emph{ee-cv} polymer solutions at \emph{c\textsuperscript{*}}. Due to relatively short relaxation times and low extension rates, coils are largely unperturbed in the IC regime before \({\dot{\varepsilon}}_{c}\) is breached.

\begin{figure*}[!tp]
\centering
\includegraphics[width=0.94\textwidth]{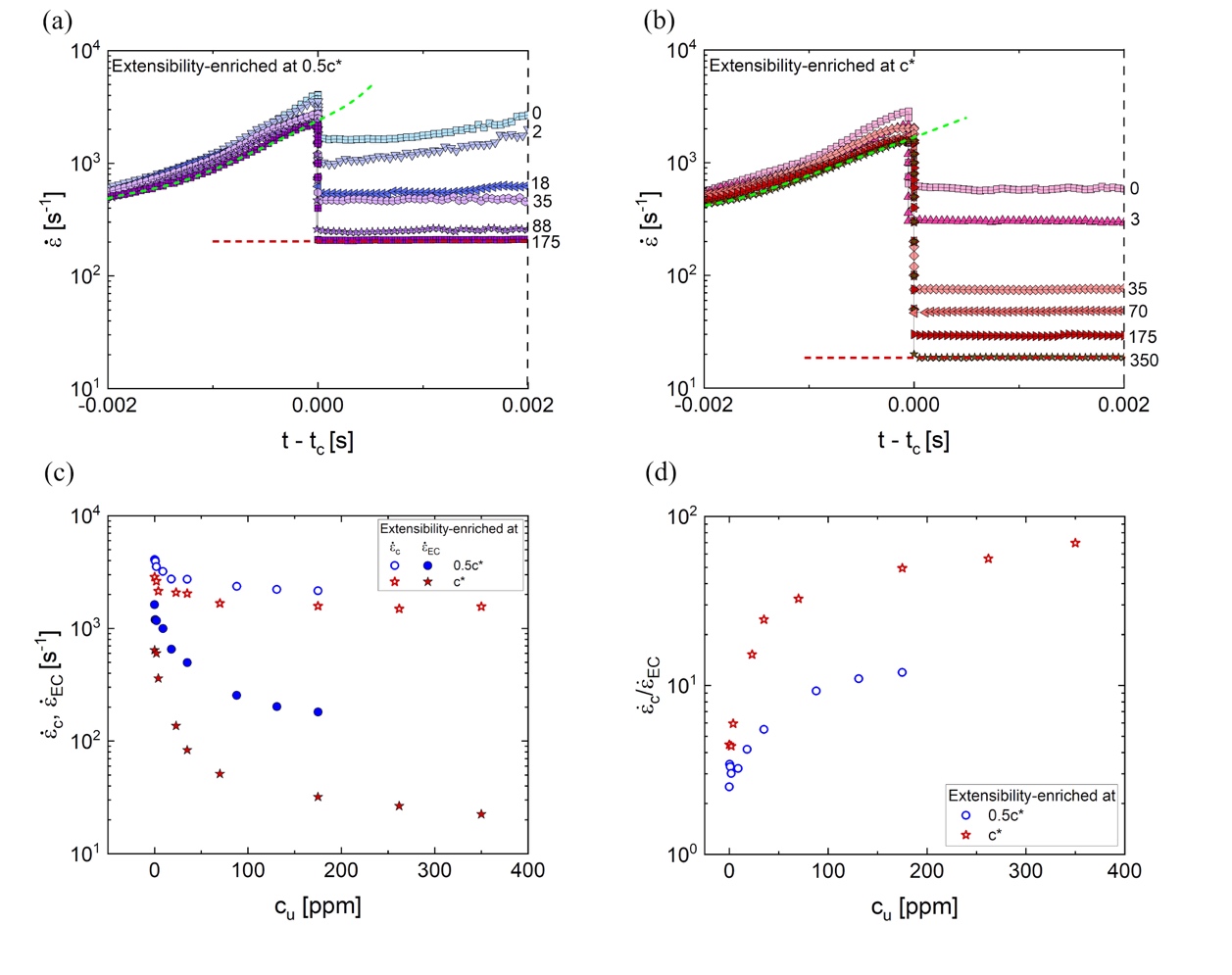}
\caption{Extensional rate variation in pinching necks of \emph{ee-cv} solutions. The extensional rate \emph{vs}. elastocapillary elapsed time is shown on a semi-log scale for all \emph{ee-cv} solutions at (a) 0.5\emph{c}\textsuperscript{*} and (b) \emph{c}\textsuperscript{*}. An IC regime (dashed teal) is followed by the EC regime (purple flat line), and the IC-EC transition involves a step-decrease. (c) Peak critical extensional rate, \({\dot{\varepsilon}}_{c}\) before the IC-EC transition and the rate in the EC regime, \({\dot{\varepsilon}}_{EC}\) are displayed on a semi-log plot as a function of the concentration of the \emph{L\textsubscript{Eu}} component. (d) The ratio of deformation rates indicates how the \emph{L\textsubscript{Eu}} fraction impacts conformation-dependent drag, coil-stretch hysteresis, and elastocapillary pinching behavior.}
\label{fig:5}
\end{figure*}

In Figure 5c, \({\dot{\varepsilon}}_{c}\), which represents the influence of mildly perturbed coil size, varies by a factor of about two. In contrast, the \({\dot{\varepsilon}}_{EC} \propto 1/\lambda_{E}\), set by the dynamics of highly extended chains, depends much more strongly on the \emph{r\textsubscript{u}} and \emph{c\textsubscript{u}} or \emph{L}\textsubscript{Eu} component. Previously, Dinic and Sharma\cite{r40} argued that the magnitudes of the two rates (\({\dot{\varepsilon}}_{c}\) and \({\dot{\varepsilon}}_{EC}\)) for flexible and highly extensible polymer solutions (like high-M\textsubscript{w} PEO solutions) are set, respectively, by the coil-stretch, \(\lambda_{c \rightarrow s}\) and stretch-coil \(\lambda_{s \rightarrow c}\) timescales. Figure 5d can be understood as \({\dot{\varepsilon}}_{c}/{\dot{\varepsilon}}_{EC} \propto \lambda_{s \rightarrow c}/\lambda_{c \rightarrow s}\). These conclusions do not rely on a low solvent viscosity. Both \ensuremath{\lambda}\textsubscript{c\ensuremath{\rightarrow}s} and \ensuremath{\lambda}\textsubscript{s\ensuremath{\rightarrow}c} scale with \ensuremath{\eta}\textsubscript{s}, so their ratio is set by the ratio of drag coefficients of stretched and coiled chains, \ensuremath{\zeta}\textsubscript{s}/\ensuremath{\zeta}\textsubscript{c}, which is independent of solvent viscosity. In a more viscous solvent (Oh \textgreater{} 1), the approach to the EC regime becomes viscocapillary rather than inertiocapillary, and the VC--EC transition is less stark than the IC--EC transition,\cite{r9,r15,r16,r40} which also changes \ensuremath{\dot{\varepsilon}}\textsubscript{c}. Figure 5c,d would then shift quantitatively, but the increase in \ensuremath{\dot{\varepsilon}}\textsubscript{c}/\ensuremath{\dot{\varepsilon}}\textsubscript{EC} with the L\textsubscript{Eu} fraction, which reflects \ensuremath{\zeta}\textsubscript{s}/\ensuremath{\zeta}\textsubscript{c} of the longest chains, is expected to persist, consistent with the similar distinction between the two rates reported by Calabrese et al.\cite{r39} for viscous PS solutions (Oh \textgreater{} 1), discussed below. Due to high flexibility and extensibility, stretched-chain hydrodynamics differ significantly from those of unperturbed coils.\cite{r40,r101,r102} As the higher-extensibility chains primarily set both \({\dot{\varepsilon}}_{c}\) and \({\dot{\varepsilon}}_{EC}\), the \emph{ee-cv} polymer solutions show a dramatic increase in \({\dot{\varepsilon}}_{c}/{\dot{\varepsilon}}_{EC}\) at only 35 ppm of the \emph{L\textsubscript{Eu}} polymer concentration. A nearly linear relationship between \({\dot{\varepsilon}}_{c}/{\dot{\varepsilon}}_{EC}\) and \(\eta_{E}^{Max}/\eta_{s}\) is shown in Supplementary Figure SF5.

In capillarity-driven pinching, the extensional rate is not imposed, and the macromolecular response is inferred from the radius evolution and rate data. Figure 5 shows how the \emph{L\textsubscript{Eu}} fraction affects the extensional rate below and above the IC-EC crossover. Calabrese et al. observed a similar distinction between the two rates\cite{r39} for their bidisperse blends prepared by adding the \emph{L\textsubscript{Eu}} component to a constant formulation recipe (a constant feedstock of lower \emph{M\textsubscript{w}} polymer solution), which we refer to as \emph{extensibility-enriched constant formulation} or \emph{ee-cf}. Calabrese et al.\cite{r39} observed that \({\dot{\varepsilon}}_{EC}\) is quite distinct from the estimate based on \(\lambda_{Z}\) (Zimm time) or \(\lambda_{S}\) (shear relaxation time), and that the \(\lambda_{E}\) of their ee-cf system depended strongly on the \emph{L\textsubscript{Eu}} fraction; they argued that the lower \({\dot{\varepsilon}}_{c}\) for the \emph{L\textsubscript{Eu}} coil-stretch transition implies that the longest chains stretch first and set the stress that competes with capillary stress. However, their physical picture does not account for conformation-dependent drag or inter- and intrachain interactions. Furthermore, both \emph{c\textsubscript{u}} and \emph{c\textsubscript{b}} increase with the addition of the \emph{L\textsubscript{Eu}} component to their \emph{ee-cf} polymer solutions, and as \emph{c\textsuperscript{*}} decreases, the degree of overlap also increases. A recent preprint that models their experimental results using the FENE-PM model and considers conformation-dependent drag reiterates that the relaxation time determined in CaBER studies is influenced by polydispersity, deformation history, and extensibility, with the primary contribution from higher-M\textsubscript{w} chains.\cite{r109} Type II and DMS Boger fluids are also examples of \emph{ee-cf} polymer solutions.\cite{r42,r46,r59} Consistent with higher polymer concentration and higher shear viscosity in semi-dilute polymer solutions, and with screened excluded-volume and hydrodynamic interactions in both unstretched and stretched chains, the \emph{ee-cf} solutions show a less stark transition to the EC regime.\cite{r7,r8,r14,r16,r40,r110}

\textbf{Contrasting influence of extensibility-enrichment on the shear and extensional rheology.} The \(\lambda_{E}\) values extracted from the EC fits to the \emph{R}-\emph{t} data decrease with increasing \emph{c}\textsubscript{b} (Figure 6a) because solutions with higher \emph{M}\textsubscript{w} reach a comparable shear viscosity at lower absolute concentrations. In contrast, for neat solutions of 600 kDa or 5000 kDa PEO, Figure 6a shows that \(\lambda_{E}\) increases with \emph{c} (polymer concentration at fixed M\textsubscript{w})\emph{.} In Figure 6b, plots of \(\lambda_{E}\) vs \emph{c\textsubscript{u}} for the two series show that \(\lambda_{E}\) increases by up to an order of magnitude upon a small addition (\textless{} 50 ppm) of the \emph{L\textsubscript{Eu}} fraction. The large difference between the two limiting cases at \emph{r}\textsubscript{u} = 0 and 100 in the 0.5\emph{c\textsuperscript{*}} or \emph{c\textsuperscript{*}} series, in terms of \(\lambda_{E}\), is consistent with previous studies.\cite{r3,r7,r9,r13,r15,r16,r40,r65} Although the overall polymer concentration in the \emph{ee-cv} solutions decreases as \emph{r\textsubscript{u}} increases, an EC regime powered by the \emph{L\textsubscript{Eu}} component becomes apparent at very low concentrations (e.g., \(r_{u} \approx 10\%\) corresponding to \(c_{u} \approx 35\ \text{ppm}\) for the \emph{c}\textsuperscript{*} series). Tables 2 and 3 list these values, along with shear data for the 0.5\emph{c}\textsuperscript{*} and \emph{c}\textsuperscript{*} series.

\begin{table*}[!tp]
\centering
\caption{Summary of results for the ee-cv PEO solutions at concentration equivalent to 0.5c\textsuperscript{*}. The first column gives the weight percentage of the 5000 kDa stock solution in the blend; the balance is the 600 kDa stock solution. Values of \emph{\ensuremath{\eta}}\textsubscript{sp}, \emph{\ensuremath{\lambda}}\textsubscript{E}, \emph{\ensuremath{\dot{\varepsilon}}}\textsubscript{c}, \emph{\ensuremath{\dot{\varepsilon}}}\textsubscript{EC}, and \emph{\ensuremath{\eta}}\textsubscript{E}\textsuperscript{max} are reported to two significant figures. \emph{\ensuremath{\dot{\varepsilon}}}\textsubscript{c} is the measured peak extension rate before the IC-EC transition, and \emph{\ensuremath{\dot{\varepsilon}}}\textsubscript{EC} = 2/(3\emph{\ensuremath{\lambda}}\textsubscript{E}) is computed from the unrounded \emph{\ensuremath{\lambda}}\textsubscript{E}.}\label{tab:2}
\small\setlength{\tabcolsep}{3pt}
\begin{tabular}{@{}
  >{\raggedright\arraybackslash}p{(\textwidth - 18\tabcolsep) * \real{0.1085}}
  >{\raggedright\arraybackslash}p{(\textwidth - 18\tabcolsep) * \real{0.0983}}
  >{\raggedright\arraybackslash}p{(\textwidth - 18\tabcolsep) * \real{0.1155}}
  >{\raggedright\arraybackslash}p{(\textwidth - 18\tabcolsep) * \real{0.1162}}
  >{\raggedright\arraybackslash}p{(\textwidth - 18\tabcolsep) * \real{0.0742}}
  >{\raggedright\arraybackslash}p{(\textwidth - 18\tabcolsep) * \real{0.0782}}
  >{\raggedright\arraybackslash}p{(\textwidth - 18\tabcolsep) * \real{0.0782}}
  >{\raggedright\arraybackslash}p{(\textwidth - 18\tabcolsep) * \real{0.1191}}
  >{\raggedright\arraybackslash}p{(\textwidth - 18\tabcolsep) * \real{0.1191}}
  >{\raggedright\arraybackslash}p{(\textwidth - 18\tabcolsep) * \real{0.0928}}@{}}
\toprule\noalign{}
\begin{minipage}[b]{\linewidth}\raggedright
\textbf{r\textsubscript{u}}
\end{minipage} & \begin{minipage}[b]{\linewidth}\raggedright
\textbf{c\textsubscript{u}}
\end{minipage} & \begin{minipage}[b]{\linewidth}\raggedright
\textbf{c\textsubscript{b}}
\end{minipage} & \begin{minipage}[b]{\linewidth}\raggedright
\textbf{\ensuremath{\eta}\textsubscript{\textit{0}}}
\end{minipage} & \begin{minipage}[b]{\linewidth}\raggedright
\textbf{\ensuremath{\eta}\textsubscript{sp}}
\end{minipage} & \begin{minipage}[b]{\linewidth}\raggedright
\textbf{\ensuremath{\lambda}\textsubscript{E}}
\end{minipage} & \begin{minipage}[b]{\linewidth}\raggedright
\textbf{t\textsubscript{f}}
\end{minipage} & \begin{minipage}[b]{\linewidth}\raggedright
\({\dot{\bm{\varepsilon}}}_{\mathbf{c}}\)
\end{minipage} & \begin{minipage}[b]{\linewidth}\raggedright
\({\dot{\bm{\varepsilon}}}_{\mathbf{EC}}\)
\end{minipage} & \begin{minipage}[b]{\linewidth}\raggedright
\(\bm{\eta}_{\mathbf{E}}^{\mathbf{max}}\)
\end{minipage} \\
\midrule\noalign{}
\bottomrule\noalign{}
\textbf{{[}wt.\%{]}} & \textbf{{[}ppm{]}} & \textbf{{[}wt. \%{]}} & \textbf{{[}mPa}\(\bullet\)\textbf{s{]}} & \textbf{{[}-{]}} & \textbf{{[}ms{]}} & \textbf{{[}ms{]}} & \textbf{{[}10\textsuperscript{3} s\textsuperscript{-1}{]}} & \textbf{{[}10\textsuperscript{3} s\textsuperscript{-1}{]}} & \textbf{{[}Pa}\(\bullet\)\textbf{s{]}} \\
0 & 0 & 0.09 & 1.4 & 0.57 & 0.41 & 5.5 & 4.1 & 1.6 & 2.2 \\
0.3 & 0.5 & 0.0898 & 1.4 & 0.52 & 0.56 & 6.5 & 4.1 & 1.2 & 2.1 \\
0.5 & 1 & 0.0896 & 1.4 & 0.53 & 0.56 & 6.5 & 3.9 & 1.2 & 2.3 \\
1 & 2 & 0.0893 & 1.4 & 0.54 & 0.57 & 6.6 & 3.5 & 1.2 & 2.7 \\
5 & 9 & 0.0864 & 1.4 & 0.52 & 0.67 & 7.1 & 3.2 & 0.99 & 3.0 \\
10 & 18 & 0.0828 & 1.3 & 0.51 & 1.0 & 10.4 & 2.7 & 0.65 & 4.7 \\
20 & 35 & 0.0755 & 1.3 & 0.48 & 1.3 & 13.5 & 2.7 & 0.50 & 8.2 \\
50 & 88 & 0.0538 & 1.3 & 0.46 & 2.6 & 16.1 & 2.4 & 0.25 & 13 \\
75 & 131 & 0.0356 & 1.2 & 0.31 & 3.3 & 25.0 & 2.2 & 0.20 & 21 \\
100 & 175 & 0.0175 & 1.1 & 0.28 & 3.7 & 31.0 & 2.2 & 0.18 & 23 \\
\end{tabular}
\end{table*}

The \(\lambda_{E}\) data for the \emph{ee-cv} solutions at 0.5\emph{c\textsuperscript{*}} show that the influence of the \emph{L\textsubscript{Eu}} component is stronger for \emph{r\textsubscript{u}} \textgreater{} 10\%. Furthermore, the \(\lambda_{E} - c_{u}\) plots show a power-law exponent of 0.6-0.7, similar to exponents reported for PEO solutions in dripping,\cite{r7} jetting, and DoS rheometry,\cite{r9,r13,r16,r17,r65} suggesting that the relative concentration of the \emph{L\textsubscript{Eu}} component primarily drives the observed response. The neat 5000 kDa PEO solutions follow the same trend. To account for the coupled effects of \emph{c} and \emph{M\textsubscript{w}}, we use the average degree of overlap or Berry number, \emph{Be}.

\begin{table*}[!tp]
\centering
\caption{Summary of results for solutions made from \emph{c}* stock solutions. The first column gives the weight percentage of the 5000 kDa stock solution in the blend; the balance is the 600 kDa stock solution. Values are reported as in Table 2.}\label{tab:3}
\small\setlength{\tabcolsep}{3pt}
\begin{tabular}{@{}
  >{\raggedright\arraybackslash}p{(\textwidth - 18\tabcolsep) * \real{0.1074}}
  >{\raggedright\arraybackslash}p{(\textwidth - 18\tabcolsep) * \real{0.0974}}
  >{\raggedright\arraybackslash}p{(\textwidth - 18\tabcolsep) * \real{0.1143}}
  >{\raggedright\arraybackslash}p{(\textwidth - 18\tabcolsep) * \real{0.1150}}
  >{\raggedright\arraybackslash}p{(\textwidth - 18\tabcolsep) * \real{0.0734}}
  >{\raggedright\arraybackslash}p{(\textwidth - 18\tabcolsep) * \real{0.0774}}
  >{\raggedright\arraybackslash}p{(\textwidth - 18\tabcolsep) * \real{0.0873}}
  >{\raggedright\arraybackslash}p{(\textwidth - 18\tabcolsep) * \real{0.1179}}
  >{\raggedright\arraybackslash}p{(\textwidth - 18\tabcolsep) * \real{0.1179}}
  >{\raggedright\arraybackslash}p{(\textwidth - 18\tabcolsep) * \real{0.0919}}@{}}
\toprule\noalign{}
\begin{minipage}[b]{\linewidth}\raggedright
\textbf{r\textsubscript{u}}
\end{minipage} & \begin{minipage}[b]{\linewidth}\raggedright
\textbf{c\textsubscript{u}}
\end{minipage} & \begin{minipage}[b]{\linewidth}\raggedright
\textbf{c\textsubscript{b}}
\end{minipage} & \begin{minipage}[b]{\linewidth}\raggedright
\textbf{\ensuremath{\eta}\textsubscript{\textit{0}}}
\end{minipage} & \begin{minipage}[b]{\linewidth}\raggedright
\textbf{\ensuremath{\eta}\textsubscript{sp}}
\end{minipage} & \begin{minipage}[b]{\linewidth}\raggedright
\textbf{\ensuremath{\lambda}\textsubscript{E}}
\end{minipage} & \begin{minipage}[b]{\linewidth}\raggedright
\textbf{t\textsubscript{f}}
\end{minipage} & \begin{minipage}[b]{\linewidth}\raggedright
\({\dot{\bm{\varepsilon}}}_{\mathbf{c}}\)
\end{minipage} & \begin{minipage}[b]{\linewidth}\raggedright
\({\dot{\bm{\varepsilon}}}_{\mathbf{EC}}\)
\end{minipage} & \begin{minipage}[b]{\linewidth}\raggedright
\(\bm{\eta}_{\mathbf{E}}^{\mathbf{max}}\)
\end{minipage} \\
\midrule\noalign{}
\bottomrule\noalign{}
\textbf{{[}wt.\%{]}} & \textbf{{[}ppm{]}} & \textbf{{[}wt. \%{]}} & \textbf{{[}mPa}\(\bullet\)\textbf{s{]}} & \textbf{{[}-{]}} & \textbf{{[}ms{]}} & \textbf{{[}ms{]}} & \textbf{{[}10\textsuperscript{3} s\textsuperscript{-1}{]}} & \textbf{{[}10\textsuperscript{3} s\textsuperscript{-1}{]}} & \textbf{{[}Pa}\(\bullet\)\textbf{s{]}} \\
0 & 0 & 0.18 & 2.0 & 1.3 & 1.0 & 8.4 & 2.9 & 0.64 & 6.5 \\
0.5 & 2 & 0.179 & 2.1 & 1.3 & 1.1 & 7.4 & 2.6 & 0.60 & 5.5 \\
1 & 4 & 0.178 & 1.9 & 1.1 & 1.9 & 16.6 & 2.1 & 0.36 & 10 \\
7 & 23 & 0.171 & 1.9 & 1.1 & 4.9 & 42.5 & 2.1 & 0.14 & 27 \\
10 & 35 & 0.166 & 1.9 & 1.1 & 8.0 & 57.9 & 2.0 & 0.083 & 39 \\
20 & 70 & 0.151 & 1.9 & 1.1 & 13 & 117.8 & 1.7 & 0.051 & 64 \\
50 & 175 & 0.108 & 1.9 & 1.1 & 21 & 170.0 & 1.6 & 0.032 & 110 \\
75 & 262 & 0.0712 & 1.7 & 0.91 & 25 & 224.8 & 1.5 & 0.027 & 130 \\
100 & 350 & 0.035 & 1.8 & 1.0 & 30 & 308.5 & 1.6 & 0.022 & 120 \\
\end{tabular}
\end{table*}

Using the Mark-Houwink-Sakurada (MHS) parameters given in Materials and Methods, we compute Be = \(\sum_{i}^{}{c_{i}KM_{i}^{\alpha}}\). Figure 6c replots the specific viscosity of the neat 600 kDa and 5000 kDa solutions and the \emph{ee-cv} solutions against this computed \emph{Be}. The specific viscosity, \emph{\ensuremath{\eta}}\textsubscript{sp} for the neat 600 kDa and 5000 kDa solutions increases linearly with \emph{Be}, with a slope of 1. In contrast, the \emph{ee-cv} polymer solutions at \emph{c}\textsuperscript{*} and 0.5\emph{c}\textsuperscript{*} exhibit nearly matched \emph{\ensuremath{\eta}}\textsubscript{sp} = 1 (red dashed line) and \emph{\ensuremath{\eta}}\textsubscript{sp} = 0.5 (blue dashed line), respectively. The clustered values (blue and red) highlight the constant shear viscosity despite variations in molecular weight, L\textsubscript{Eu} fraction, and concentration.

\begin{figure*}[!tp]
\centering
\includegraphics[width=0.94\textwidth]{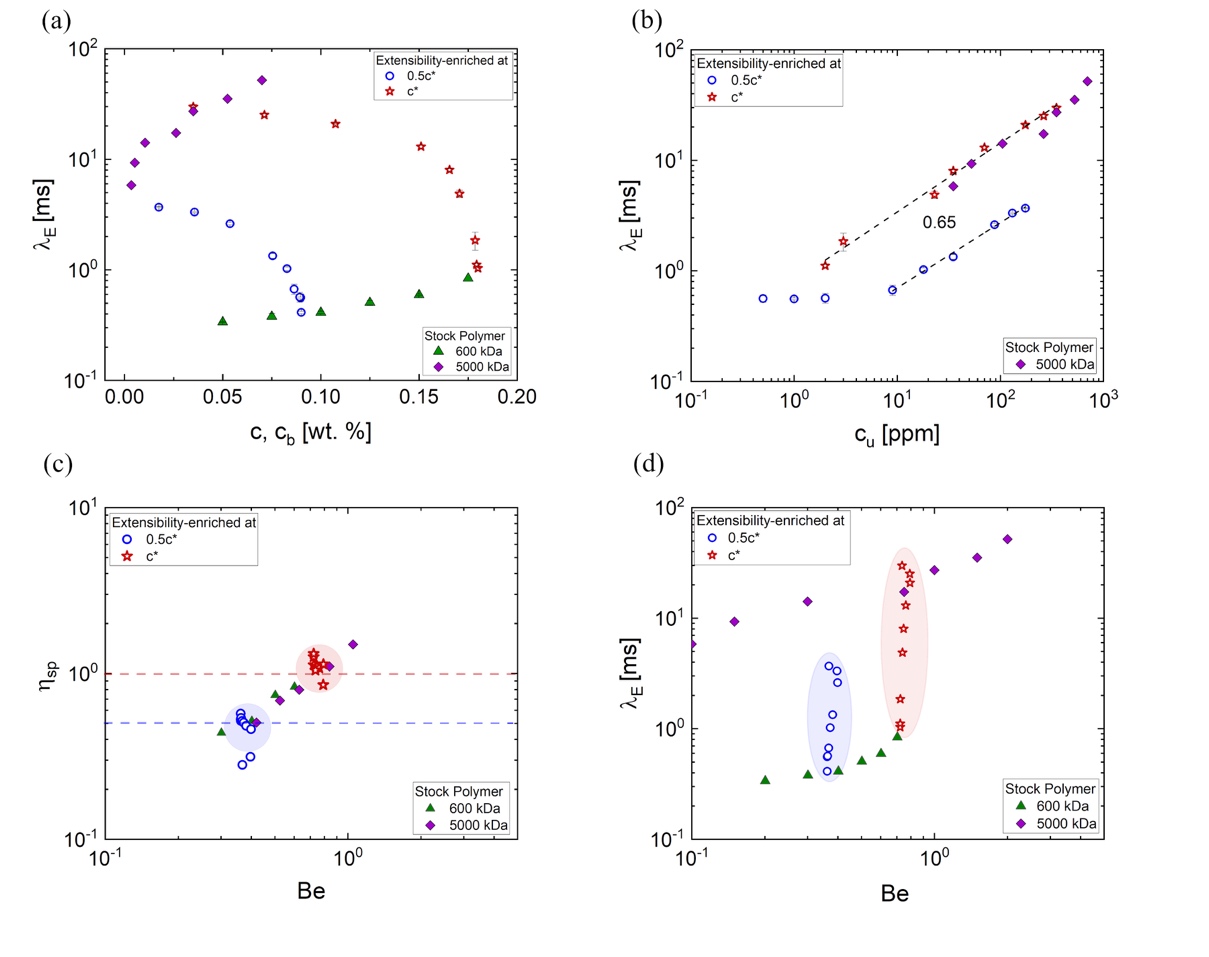}
\caption{Influence of extensibility-enrichment at a fixed degree of overlap on shear and extensional rheology. (a) Variation in extensional relaxation time, \(\lambda_{E}\) with \emph{c\textsubscript{b}} or the overall polymer concentration in the \emph{ee-cv} solutions. (b) The extensional relaxation time, \(\lambda_{E}\) as a function of \emph{c\textsubscript{u}} illustrates the dominant effect of the \emph{L\textsubscript{Eu}} fraction. Both increase approximately as \emph{c}\textsuperscript{0.65}; because \emph{c}\textsubscript{b} and \emph{c}\textsubscript{u} co-vary in ee-cv blends at fixed \emph{Be}, this exponent is an empirical correlation rather than an independent scaling law. (c) The specific viscosity of the \emph{ee-cv} blends and neat 600 kDa and 5000 kDa PEO solutions varies by at most a factor of two as a function of Be. (d) The extensional relaxation times for the \emph{ee-cv} solutions increase dramatically despite constant \emph{Be}.}
\label{fig:6}
\end{figure*}

Figure 6d shows that, despite a comparable degree of overlap, \emph{Be}, increasing \emph{r\textsubscript{u}} or the \emph{L\textsubscript{Eu}} fraction enhances the \(\lambda_{E}\) of \emph{ee-cv} solutions by about 9-fold in the 0.5\emph{c\textsuperscript{*}} series and about 30-fold in the \emph{c\textsuperscript{*}} series. The \(\lambda_{E}\) vs \emph{Be} data for the neat 600 kDa and 5000 kDa PEO solutions show a concentration dependence consistent with previous studies.\cite{r9,r13,r14,r15,r16,r17,r40,r59,r65,r90} Prabhakar et al.\cite{r23,r101,r102} and Dinic and Sharma\cite{r13,r15,r40} argue that the \(\lambda_{E}\) of unentangled solutions can be described using Rouse-Zimm chain dynamics, as tension and the degree of overlap set the blob size of the hydrodynamically stretched chains. Previously, Dinic and Sharma showed that higher \emph{L\textsubscript{E}} results in much longer \(\lambda_{E}\) and higher extensional viscosity for unentangled PEO solutions (M\textsubscript{w} = 1000 kDa), even though shear viscosity, concentration, and the equilibrium coil size match those of hydroxyethyl cellulose (HEC, M\textsubscript{w} = 720 kDa) solutions.\cite{r15,r40,r60} Furthermore, the authors argued that \emph{M\textsubscript{w}} and \emph{L\textsubscript{E}} influence the pinching dynamics, the \(\lambda_{E} \propto c^{m}\) exponent, the extensional viscosity, and the possibility of a coil-stretch transition and hysteresis during pinching. Schroeder \emph{et al.}\cite{r111,r112} and Hsieh and Larson\cite{r113,r114,r115} showed that coil-stretch hysteresis arises in extensional flows if the ratio of drag coefficients of a stretched chain to a coil \({\zeta_{s}/\zeta}_{c}\) exceeds 4.5. This ratio can be estimated as \(\zeta_{s}/\zeta_{c} \approx R_{\max}/R_{coil}\ln(R_{\max}/d) > 4.5\) or \(\zeta_{s}/\zeta_{c} \approx L_{E\ }/\ln(N_{K}b_{K}/d) > 4.5\). For solutions of polysaccharides and of flexible but low-extensibility polymers, which cannot display coil-stretch hysteresis, the difference between stretched and unperturbed chain hydrodynamics is less stark.\cite{r40,r60,r110,r116} Likewise, the \(\lambda_{E} - c\) plots of Soetrisno et al. for low-M\textsubscript{w}, high-M\textsubscript{w} (\({\zeta_{s}/\zeta}_{c} > 4.5\)), and polydisperse poly(acrylamide) (PAM)\cite{r110} show the influence of extensibility and dispersity. Thus, three macromolecular properties\cite{r13,r40} ---flexibility, extensibility, and segmental dissymmetry (which depends on \(b_{K}/d\)) ---determine the stretched polymer's hydrodynamics, pinching dynamics, and extensional rheology (\(\lambda_{E}\) and \(\eta_{E}\)). More recently, Calabrese et al. reached similar conclusions for six polymers of varying flexibility, including PS, PEO, CMC, and DNA.\cite{r117}

Capillarity-driven extensional rheometry has advanced rapidly from early jetting and step-stretch studies in the 1980s to dripping, CaBER-SRM, Trimaster, and DoS rheometry\cite{r1,r2,r3,r5,r6,r7,r8,r9,r10,r11,r12,r13,r14,r15,r16,r17,r18,r19,r27,r39,r74,r75,r117}. An ever-growing dataset\cite{r39,r65,r66,r69,r82,r90,r91,r92,r93,r94,r116,r117,r118,r119,r120,r121,r122,r123,r124} examines the impact of molecular weight and concentration, \cite{r9,r13,r17,r65} local flexibility,\cite{r40,r60} extensibility, \cite{r15,r60,r110,r116}segmental dissymmetry,\cite{r40} associative interactions, \cite{r69,r82,r116,r123,r124} and excluded volume interactions on \emph{\ensuremath{\lambda}}\textsubscript{E} of neutral polymer solutions. Careful assessment of the response of these extensibility-enriched polymer solutions suggests that the elastocapillary response essentially reflects the stretched-chain hydrodynamics of the most extended or most extensible chains, although the surrounding shorter chains modify it. Comparing blends at matched \emph{c}\textsubscript{u} isolates the role of the shorter chains (Tables 2 and 3). At \emph{c}\textsubscript{u} = 175 ppm, \emph{\ensuremath{\lambda}}\textsubscript{E} of the \emph{c}\textsuperscript{*} blend (\emph{r}\textsubscript{u} = 50\%, containing 0.090 wt.\% 600 kDa PEO) is 21 ms, about six times that of the neat 5000 kDa solution (3.7 ms), although \emph{\ensuremath{\eta}}\textsubscript{\textit{0}} increases only by a factor of 1.7. More generally, for \emph{c}\textsubscript{u} \ensuremath{\gtrsim} 20 ppm, \emph{\ensuremath{\lambda}}\textsubscript{E} in the \emph{c}\textsuperscript{*} series exceeds that in the 0.5\emph{c}\textsuperscript{*} series at the same \emph{c}\textsubscript{u} by a factor of 4--6, whereas \emph{\ensuremath{\eta}}\textsubscript{\textit{0}} differs by \ensuremath{\approx}1.5. Hence, the shorter chains enhance \emph{\ensuremath{\lambda}}\textsubscript{E} well beyond their contribution to shear viscosity, consistent with concentration-dependent drag on stretched chains in crowded solutions.

\textbf{Practical implications of formulating extensibility-enriched solutions or formulations:} The \emph{ee-cv} polymer solutions emulate industrial or practical recipes that keep shear viscosity fixed but enhance extensional response with less added polymer. Such a combination is highly desirable for agricultural, pharmaceutical, and cosmetic applications that require polymer additives for control over spray drift, drop sizes, drop impact, and effective delivery, while minimizing polymer in deposited drops.\cite{r25,r69,r119,r125} Many formulations are instead \emph{ee-cf}: a fixed base formula, in which only the amount of the \emph{L\textsubscript{Eu}} fraction is varied to tune processability. Examples include printable inks and nail lacquers,\cite{r9,r126,r127} sprayable paints and coatings,\cite{r128} agricultural and industrial sprays (to reduce drift),\cite{r25,r69,r119} printed electronics and photovoltaics,\cite{r129} saliva substitutes,\cite{r125} and many vegan foods.\cite{r61,r62,r99,r100} In some scenarios, the total polymer concentration is fixed, but \emph{M\textsubscript{wu}} is varied. We previously described such extensibility-enriched constant-polymer (\emph{ee-cp}) spinnability for centrifugally spun polystyrene fibers,\cite{r37} where increasing the \emph{L\textsubscript{Eu}} component enhanced extensional viscosity and relaxation time, increasing stringiness and the likelihood of forming continuous fibers with the same polymer content in the spinning dope. The concept of extensibility-enriched spinnability also applies within the \emph{ee-cf} framework, and previous studies recommend \emph{L\textsubscript{Eu}} polymer additives such as PEO to improve centrifugal spinning of nonwovens,\cite{r130,r131} electrospinning of protein fibers for food applications\cite{r132,r133} and electrospinning of polysaccharides, such as chitosan and sodium alginate.\cite{r134,r135,r136,r137,r138}

\section{Conclusions}

Extensibility-enriched constant (shear) viscosity solutions, or \emph{ee-cv} solutions, were prepared by blending stock solutions of 5000 kDa and 600 kDa PEO at \emph{c}\textsuperscript{*} and 0.5\emph{c}\textsuperscript{*}. We show that a small amount of an ultrahigh molecular weight or high-extensibility additive can significantly alter the pinching dynamics and extensional rheology response. The critical extensional rate reached before the transition from inertiocapillary (IC) to elastocapillary (EC) pinching depends much more weakly on the higher-extensibility fraction than the lower, constant extensional rate in the EC regime. The peak rate observed before the IC-EC transition depends on the macromolecular dynamics of nearly unperturbed ultrahigh-extensibility chains. However, the elastocapillary span, extensional relaxation time, apparent extensional viscosity, and filament lifespan depend strongly on the concentration of the ultrahigh molecular weight or ultrahigh extensibility component. Our design of experiments suggests that increasing the \emph{L\textsubscript{Eu}} component enables the creation of polymer solutions or formulations with comparable shear viscosity and less added polymer, while simultaneously increasing the apparent extensional relaxation time and perceived stringiness, as manifested in the filament lifespan. Hence, increasing the proportion of ultrahigh-extensibility (\(L_{Eu}\)) chains, i.e., extensibility enrichment, can be a pathway to macromolecular engineering of polymeric solutions and formulations where control over pinching dynamics and extensional rheological response is necessary.

\section*{Acknowledgments}
We acknowledge discussions with Gareth McKinley (MIT), Paulo Arratia (UPenn), Howard Stone (Princeton), Marc-Antoine Fardin (CNRS), and many current and former members of the ODESlab, especially Jelena Dinic, Carina Martinez, and Abdullah Amer. We would like to thank the editor and the reviewers for engaging us in intense rounds of discussion on various aspects of capillarity-based measurements and Boger fluids.


\begin{thebibliography}{999}
\bibitem{r1} Yarin, A. L. \textit{Free Liquid Jets and Films: Hydrodynamics and Rheology}; Longman Scientific \& Technical: Harlow, UK, and John Wiley \& Sons: New York, 1993.
\bibitem{r2} Entov, V. M.; Yarin, A. L. Influence of Elastic Stresses on the Capillary Breakup of Jets of Dilute Polymer Solutions. \textit{Fluid Dyn.} 1984, 19, 21–29.
\bibitem{r3} Clasen, C.; Plog, J. P.; Kulicke, W. M.; Owens, M.; Macosko, C.; Scriven, L. E.; Verani, M.; McKinley, G. H. How Dilute Are Dilute Solutions in Extensional Flows? \textit{J. Rheol.} 2006, 50, 849–881.
\bibitem{r4} Sharma, V.; Haward, S. J.; Serdy, J.; Keshavarz, B.; Soderlund, A.; Threlfall-Holmes, P.; McKinley, G. H. The Rheology of Aqueous Solutions of Ethyl Hydroxy-Ethyl Cellulose (EHEC) and Its Hydrophobically Modified Analogue (hmEHEC): Extensional Flow Response in Capillary Break-up, Jetting (ROJER) and in a Cross-Slot Extensional Rheometer. \textit{Soft Matter} 2015, 11, 3251–3270.
\bibitem{r5} Mathues, W.; Formenti, S.; McIlroy, C.; Harlen, O. G.; Clasen, C. CaBER vs ROJER—Different Time Scales for the Thinning of a Weakly Elastic Jet. \textit{J. Rheol.} 2018, 62, 1135–1153.
\bibitem{r6} Amarouchene, Y.; Bonn, D.; Meunier, J.; Kellay, H. Inhibition of the Finite-Time Singularity during Droplet Fission of a Polymeric Fluid. \textit{Phys. Rev. Lett.} 2001, 86, 3558–3561.
\bibitem{r7} Tirtaatmadja, V.; McKinley, G. H.; Cooper-White, J. J. Drop Formation and Breakup of Low Viscosity Elastic Fluids: Effects of Molecular Weight and Concentration. \textit{Phys. Fluids} 2006, 18, 043101.
\bibitem{r8} Rajesh, S.; Thiévenaz, V.; Sauret, A. Transition to the Viscoelastic Regime in the Thinning of Polymer Solutions. \textit{Soft Matter} 2022, 18, 3147–3156.
\bibitem{r9} Dinic, J.; Jimenez, L. N.; Sharma, V. Pinch-Off Dynamics and Dripping-onto-Substrate (DoS) Rheometry of Complex Fluids. \textit{Lab Chip} 2017, 17, 460–473.
\bibitem{r10} Merchiers, J.; Slykas, C. L.; Martínez Narváez, C. D.; Buntinx, M.; Deferme, W.; Peeters, R.; Reddy, N. K.; Sharma, V. Fiber Engineering Trifecta of Spinnability, Morphology, and Properties: Centrifugally Spun Versus Electrospun Fibers. \textit{ACS Appl. Polym. Mater.} 2022, 4, 2022–2035.
\bibitem{r11} Petrie, C. J. S. One Hundred Years of Extensional Flow. \textit{J. Non-Newtonian Fluid Mech.} 2006, 137, 1–14.
\bibitem{r12} McKinley, G. H. Visco-Elasto-Capillary Thinning and Break-up of Complex Fluids. \textit{Rheol. Rev.} 2005, 1–48.
\bibitem{r13} Dinic, J.; Martínez Narváez, C. D. V.; Sharma, V. Rheology of Unentangled Polymer Solutions Depends on Three Macromolecular Properties: Flexibility, Extensibility, and Segmental Dissymmetry. In \textit{Macromolecular Engineering}, Hadjichristidis, N.; Gnanou, Y.; Matyjaszewski, K.; Muthukumar, M., Eds. Wiley Online: 2022; pp 1–36.
\bibitem{r14} Jimenez, L. N.; Dinic, J.; Parsi, N.; Sharma, V. Extensional Relaxation Time, Pinch-Off Dynamics and Printability of Semi-Dilute Polyelectrolyte Solutions. \textit{Macromolecules} 2018, 51, 5191–5208.
\bibitem{r15} Dinic, J.; Sharma, V. Macromolecular Relaxation, Strain, and Extensibility Determine Elastocapillary Thinning and Extensional Viscosity of Polymer Solutions. \textit{Proc. Natl. Acad. Sci. U.S.A.} 2019, 116, 8766–8774.
\bibitem{r16} Dinic, J.; Biagioli, M.; Sharma, V. Pinch-Off Dynamics and Extensional Relaxation Times of Intrinsically Semi-Dilute Polymer Solutions Characterized by Dripping-onto-Substrate Rheometry. \textit{J. Polym. Sci., Part B: Polym. Phys.} 2017, 55, 1692–1704.
\bibitem{r17} Dinic, J.; Zhang, Y.; Jimenez, L. N.; Sharma, V. Extensional Relaxation Times of Dilute, Aqueous Polymer Solutions. \textit{ACS Macro Lett.} 2015, 4, 804–808.
\bibitem{r18} Vadillo, D. C.; Mathues, W.; Clasen, C. Microsecond Relaxation Processes in Shear and Extensional Flows of Weakly Elastic Polymer Solutions. \textit{Rheol. Acta} 2012, 51, 755–769.
\bibitem{r19} Vadillo, D. C.; Tuladhar, T. R.; Mulji, A. C.; Jung, S.; Hoath, S. D.; Mackley, M. R. Evaluation of the Inkjet Fluid’s Performance Using the “Cambridge Trimaster” Filament Stretch and Break-up Device. \textit{J. Rheol.} 2010, 54, 261–282.
\bibitem{r20} Edano, L. B.; Sharma, V. Viscoelastocapillary Extensional De-Oh or VE-DeOh Stringiness of Unentangled Polymer Solutions. \textit{arXiv preprint arXiv:2609.19624} 2026.
\bibitem{r21} Doi, M.; Edwards, S. F. \textit{The Theory of Polymer Dynamics}. Oxford University Press: New York, 1986; p 406.
\bibitem{r22} Larson, R. G. The Rheology of Dilute Solutions of Flexible Polymers: Progress and Problems. \textit{J. Rheol.} 2005, 49, 1–70.
\bibitem{r23} Prakash, J. R. Universal Dynamics of Dilute and Semidilute Solutions of Flexible Linear Polymers. \textit{Curr. Opin. Colloid Interface Sci.} 2019, 43, 63–79.
\bibitem{r24} Wagner, C.; Amarouchene, Y.; Bonn, D.; Eggers, J. Droplet Detachment and Satellite Bead Formation in Viscoelastic Fluids. \textit{Phys. Rev. Lett.} 2005, 95.
\bibitem{r25} Christanti, Y.; Walker, L. M. Quantifying Air Atomization of Viscoelastic Fluids through Fluid Relaxation Times. \textit{Atomization Sprays} 2006, 16, 777–790.
\bibitem{r26} Ardekani, A.; Sharma, V.; McKinley, G. H. Dynamics of Bead Formation, Filament Thinning and Breakup of Weakly Viscoelastic Jets. \textit{J. Fluid Mech.} 2010, 665, 46–56.
\bibitem{r27} Bazilevsky, A. V.; Entov, V. M.; Rozhkov, A. N. In \textit{Liquid Filament Microrheometer and Some of Its Applications}, Third European Rheology Conference and Golden Jubilee Meeting of the British Society of Rheology, Edinburgh, UK, Elsevier: Edinburgh, UK, 1990; pp 41–43.
\bibitem{r28} Anna, S. L.; McKinley, G. H. Elasto-Capillary Thinning and Breakup of Model Elastic Liquids. \textit{J. Rheol.} 2001, 45, 115–138.
\bibitem{r29} McKinley, G. H.; Sridhar, T. Filament-Stretching Rheometry of Complex Fluids. \textit{Annu. Rev. Fluid Mech.} 2002, 34, 375–415.
\bibitem{r30} Keller, J. B.; Miksis, M. J. Surface Tension Driven Flows. \textit{SIAM J. Appl. Math.} 1983, 43, 268–277.
\bibitem{r31} Papageorgiou, D. T. On the Breakup of Viscous Liquid Threads. \textit{Phys. Fluids} 1995, 7, 1529–1544.
\bibitem{r32} Eggers, J. Nonlinear Dynamics and Breakup of Free-Surface Flows. \textit{Rev. Mod. Phys.} 1997, 69, 865–929.
\bibitem{r33} Fardin, M.-A.; Hautefeuille, M.; Sharma, V. Spreading, Pinching, and Coalescence: The Ohnesorge Units. \textit{Soft Matter} 2022, 18, 3291–3303.
\bibitem{r34} Fardin, M. A.; Hautefeuille, M.; Sharma, V. Dynamic Duos: The Building Blocks of Dimensional Mechanics. \textit{Soft Matter} 2024, 20, 5475–5508.
\bibitem{r35} Entov, V. M.; Hinch, E. J. Effect of a Spectrum of Relaxation Times on the Capillary Thinning of a Filament of Elastic Liquid. \textit{J. Non-Newtonian Fluid Mech.} 1997, 72, 31–53.
\bibitem{r36} Palangetic, L.; Reddy, N. K.; Srinivasan, S.; Cohen, R. E.; McKinley, G. H.; Clasen, C. Dispersity and Spinnability: Why Highly Polydisperse Polymer Solutions Are Desirable for Electrospinning. \textit{Polymer} 2014, 55, 4920–4931.
\bibitem{r37} Merchiers, J.; Reddy, N. K.; Sharma, V. Extensibility-Enriched Spinnability and Enhanced Sorption and Strength of Centrifugally Spun Polystyrene Fiber Mats. \textit{Macromolecules} 2022, 55, 942–955.
\bibitem{r38} Yu, J. H.; Fridrikh, S. V.; Rutledge, G. C. The Role of Elasticity in the Formation of Electrospun Fibers. \textit{Polymer} 2006, 47, 4789–4797.
\bibitem{r39} Calabrese, V.; Shen, A. Q.; Haward, S. J. Effects of Polydispersity and Concentration on Elastocapillary Thinning of Dilute Polymer Solutions. \textit{Phys. Rev. X} 2025, 15, 021025.
\bibitem{r40} Dinic, J.; Sharma, V. Flexibility, Extensibility, and Ratio of Kuhn Length to Packing Length Govern the Pinching Dynamics, Coil-Stretch Transition, and Rheology of Polymer Solutions. \textit{Macromolecules} 2020, 53, 4821–4835.
\bibitem{r41} Boger, D. V. Highly Elastic Constant Viscosity Fluid. \textit{J. Non-Newtonian Fluid Mech.} 1977/1978, 3, 87–91.
\bibitem{r42} James, D. F. Boger Fluids. \textit{Annu. Rev. Fluid Mech.} 2009, 41, 129–142.
\bibitem{r43} Macosko, C. W. \textit{Rheology: Principles, Measurements and Applications}. VCH Publishers Inc: New York, 1994.
\bibitem{r44} Sharma, V.; McKinley, G. H. An Intriguing Empirical Rule for Computing the First Normal Stress Difference from Steady Shear Viscosity Data for Concentrated Polymer Solutions and Melts. \textit{Rheol. Acta} 2012, 51, 487–495.
\bibitem{r45} Jones, W. M.; Price, A. H.; Walters, K. The Motion of a Sphere Falling under Gravity in a Constant-Viscosity Elastic Liquid. \textit{J. Non-Newtonian Fluid Mech.} 1994, 53, 175–196.
\bibitem{r46} Dontula, P.; Macosko, C. W.; Scriven, L. E. Model Elastic Liquids with Water-Soluble Polymers. \textit{AIChE J.} 1998, 44, 1247–1255.
\bibitem{r47} Drost, S.; Westerweel, J. Interaction Effects in Multi-Outlet Viscoelastic Contraction Flow. \textit{J. Non-Newtonian Fluid Mech.} 2014, 213, 31–38.
\bibitem{r48} Sankaran, A. K.; Dros, D. A.; Meerman, H. J.; Picken, S. J.; Kreutzer, M. T. Increasing the Stability of High Contraction Ratio Flow of Boger Fluids by Pre-Deformation. \textit{J. Non-Newtonian Fluid Mech.} 2013, 196, 27–35.
\bibitem{r49} Becerra, M.; Carvalho, M. S. Stability of Viscoelastic Liquid Curtain. \textit{Chem. Eng. Process.} 2011, 50, 445–449.
\bibitem{r50} Romero, O. J.; Suszynski, W. J.; Scriven, L. E.; Carvalho, M. S. Low-Flow Limit in Slot Coating of Dilute Solutions of High Molecular Weight Polymer. \textit{J. Non-Newtonian Fluid Mech.} 2004, 118, 137–156.
\bibitem{r51} Karim, A. M.; Suszynski, W. J.; Pujari, S.; Francis, L. F.; Carvalho, M. S. Delaying Breakup and Avoiding Air Entrainment in Curtain Coating Using a Two-Layer Liquid Structure. \textit{Chem. Eng. Sci.} 2020, 213, 115376.
\bibitem{r52} Corona, P. T.; Ruocco, N.; Weigandt, K. M.; Leal, L. G.; Helgeson, M. E. Probing Flow-Induced Nanostructure of Complex Fluids in Arbitrary 2D Flows Using a Fluidic Four-Roll Mill (FFoRM). \textit{Sci. Rep.} 2018, 8, 1–18.
\bibitem{r53} Wang, J.; James, D. F. Lubricated Extensional Flow of Viscoelastic Fluids in a Convergent Microchannel. \textit{J. Rheol.} 2011, 55, 1103–1126.
\bibitem{r54} Gaillard, A.; Roché, M.; Lerouge, S.; Gay, C.; Lebon, L.; Limat, L. Viscoelastic Liquid Curtains: Experimental Results on the Flow of a Falling Sheet of Polymer Solution. \textit{J. Fluid Mech.} 2019, 873, 358–409.
\bibitem{r55} Gaillard, A.; Herrada, M. A.; Deblais, A.; Eggers, J.; Bonn, D. Beware of CaBER: Filament Thinning Rheometry Does Not Always Give ‘The’ Relaxation Time of Polymer Solutions. \textit{Phys. Rev. Fluids} 2024, 9, 073302.
\bibitem{r56} Gaillard, A.; Herrada, M. A.; Deblais, A.; Van Poelgeest, C.; Laruelle, L.; Eggers, J.; Bonn, D. When Does the Elastic Regime Begin in Viscoelastic Pinch-Off? \textit{J. Fluid Mech.} 2025, 1005, A10.
\bibitem{r57} Wang, H.-Y.; Prabhakar, R.; Ravi Prakash, J.; Larson, R. G. Using Brownian Dynamics Simulations to Demystify Capillary Breakup Extensional Rheometry (CaBER). \textit{J. Rheol.} 2025, 69, 641–656.
\bibitem{r58} Hu, N.; Hwang, J.; Ruangkriengsin, T.; Stone, H. A. Revealing Actual Viscoelastic Relaxation Times in Capillary Breakup. \textit{Phys. Rev. Lett.} 2025, 135, 048201.
\bibitem{r59} Kubinski, A.; Albreiki, F.; Dinic, J.; Rathore, P.; Sharma, V. Extensional Rheology of Elastoviscous Aqueous PEO/PEG or DMS Boger Fluids and Weakly Elastic Alternatives for Investigating Viscoelastic Flows and Instabilities. \textit{J. Non-Newtonian Fluid Mech.} 2024, 333, 105319.
\bibitem{r60} Dinic, J.; Sharma, V. Power Laws Dominate Shear and Extensional Rheology Response and Capillarity-Driven Pinching Dynamics of Entangled Hydroxyethyl Cellulose (HEC) Solutions. \textit{Macromolecules} 2020, 53, 3424–3437.
\bibitem{r61} Nikolova, N. N.; Narváez, C. D. V. M.; Hassan, L.; Nicholson, R. A.; Boehm, M. W.; Baier, S. K.; Sharma, V. Rheology and Dispensing of Real and Vegan Mayo: The Chickpea or Egg Problem. \textit{Soft Matter} 2023, 19, 9413–9427.
\bibitem{r62} Hassan, L.; Al Zahabi, K.; Nikolova, N. N.; Boehm, M. W.; Baier, S. K.; Sharma, V. Rheology of Animal and Plant Milks Featuring Dripping-onto-Substrate Protocols. \textit{Phys. Fluids} 2025, 37.
\bibitem{r63} Niedzwiedz, K.; Buggisch, H.; Willenbacher, N. Extensional Rheology of Concentrated Emulsions as Probed by Capillary Breakup Elongational Rheometry (CaBER). \textit{Rheol. Acta} 2010, 49, 1103–1116.
\bibitem{r64} Matsumoto, Y.; Kawaguchi, M.; Tagawa, Y. Experimental Study on the Relationship between Extensional and Shear Rheology of Low-Viscosity Power-Law Fluids. \textit{J. Non-Newtonian Fluid Mech.} 2025, 343, 105436.
\bibitem{r65} Sur, S.; Rothstein, J. Drop Breakup Dynamics of Dilute Polymer Solutions: Effect of Molecular Weight, Concentration, and Viscosity. \textit{J. Rheol.} 2018, 62, 1245–1259.
\bibitem{r66} Yamani, S.; Raj, Y.; Zaki, T. A.; McKinley, G. H.; Bischofberger, I. Spatiotemporal Signatures of Elastoinertial Turbulence in Viscoelastic Planar Jets. \textit{Phys. Rev. Fluids} 2023, 8, 064610.
\bibitem{r67} Mark, J. E. \textit{Polymer Data Handbook}. Oxford University Press, New York: 2009; Vol. 27.
\bibitem{r68} Keller, A.; Odell, J. A. The Extensibility of Macromolecules in Solution; a New Focus for Macromolecular Science. \textit{Colloid Polym. Sci.} 1985, 263, 181–201.
\bibitem{r69} Lhota, R. C.; Learsch, R. W.; Temme, J.; Coburn, V.; Kornfield, J. A. Mist-Control of Polyalphaolefin (PAO) Lubricants Using Long Pairwise End-Associative Polymers. \textit{J. Non-Newtonian Fluid Mech.} 2024, 326, 105197.
\bibitem{r70} Garrepally, S.; Jouenne, S.; Olmsted, P. D.; Lequeux, F. Scission of Flexible Polymers in Contraction Flow: Predicting the Effects of Multiple Passages. \textit{J. Rheol.} 2020, 64, 601–614.
\bibitem{r71} Joseph, J. B.; Rothstein, J. P. Recovery Dynamics and Polymer Scission in Capillary Breakup Extensional Rheometry. \textit{J. Non-Newtonian Fluid Mech.} 2025, 337, 105396.
\bibitem{r72} Bhat, P. P.; Appathurai, S.; Harris, M. T.; Pasquali, M.; McKinley, G. H.; Basaran, O. A. Formation of Beads-on-a-String Structures during Break-up of Viscoelastic Filaments. \textit{Nat. Phys.} 2010, 6, 625–631.
\bibitem{r73} Stelter, M.; Brenn, G.; Yarin, A. L.; Singh, R. P.; Durst, F. Validation and Application of a Novel Elongational Device for Polymer Solutions. \textit{J. Rheol.} 2000, 44, 595–616.
\bibitem{r74} Campo-Deano, L.; Clasen, C. The Slow Retraction Method (SRM) for the Determination of Ultra-Short Relaxation Times in Capillary Breakup Extensional Rheometry Experiments. \textit{J. Non-Newtonian Fluid Mech.} 2010, 165, 1688–1699.
\bibitem{r75} Sousa, P. C.; Vega, E. J.; Sousa, R. G.; Montanero, J. M.; Alves, M. A. Measurement of Relaxation Times in Extensional Flow of Weakly Viscoelastic Polymer Solutions. \textit{Rheol. Acta} 2017, 56, 11–20.
\bibitem{r76} Aisling, A.; Saraka, R.; Alvarez, N. J. The Importance of Initial Extension Rate on Elasto-Capillary Thinning of Dilute Polymer Solutions. \textit{J. Non-Newtonian Fluid Mech.} 2024, 333, 105321.
\bibitem{r77} Miller, E.; Clasen, C.; Rothstein, J. P. The Effect of Step-Stretch Parameters on Capillary Breakup Extensional Rheology (CaBER) Measurements. \textit{Rheol. Acta} 2009, 48, 625–639.
\bibitem{r78} Warwaruk, L.; Zinelis, K.; Ewoldt, R. H.; Macosko, C. W.; McKinley, G. H. DoS Dos and Don'ts. \textit{arXiv preprint arXiv:2511.17360} 2025.
\bibitem{r79} Bazilevsky, A. V.; Entov, V. M.; Rozhkov, A. N. Breakup of a Liquid Bridge as a Method of Rheological Testing of Biological Fluids. \textit{Fluid Dyn.} 2011, 46, 613–622.
\bibitem{r80} Dinic, J.; Sharma, V. Computational Analysis of Self-Similar Capillary-Driven Thinning and Pinch-Off Dynamics during Dripping Using the Volume-of-Fluid Method. \textit{Phys. Fluids} 2019, 31, 021211.
\bibitem{r81} Zinelis, K.; Abadie, T.; McKinley, G. H.; Matar, O. The Fluid Dynamics of a Viscoelastic Fluid Dripping onto a Substrate. \textit{Soft Matter} 2024, 20, 8198–8214.
\bibitem{r82} Martínez Narváez, C. D. V.; Mazur, T.; Sharma, V. Dynamics and Extensional Rheology of Polymer-Surfactant Association Complexes. \textit{Soft Matter} 2021, 17, 6116–6126.
\bibitem{r83} McKinley, G. H.; Tripathi, A. How to Extract the Newtonian Viscosity from Capillary Breakup Measurements in a Filament Rheometer. \textit{J. Rheol.} 2000, 44, 653–670.
\bibitem{r84} Allgood, C.; Jones, T. J. Capillary Thinning Extensional Rheometry for Newtonian Fluids. \textit{J. Rheol.} 2025, 69, 1017–1035.
\bibitem{r85} Connell, J.; Rudman, M.; Prabhakar, R. Influence of Volume and Aspect Ratio of Liquid Bridges on Capillary Breakup Rheometry. \textit{Phys. Fluids} 2022, 34.
\bibitem{r86} Colby, R. H. Fiber Spinning from Polymer Solutions. \textit{J. Rheol.} 2023, 67, 1251–1255.
\bibitem{r87} Sharma, V.; Jaishankar, A.; Wang, Y. C.; McKinley, G. H. Rheology of Globular Proteins: Apparent Yield Stress, High Shear Rate Viscosity and Interfacial Viscoelasticity of Bovine Serum Albumin Solutions. \textit{Soft Matter} 2011, 7, 5150–5160.
\bibitem{r88} Merchiers, J.; Martinez Narváez, C. D. V.; Slykas, C.; Reddy, N. K.; Sharma, V. Evaporation and Rheology Chart the Processability Map for Centrifugal Force Spinning. \textit{Macromolecules} 2021, 54, 11061–11073.
\bibitem{r89} Robertson, B. P.; Calabrese, M. A. Evaporation-Controlled Dripping-onto-Substrate (DoS) Extensional Rheology of Viscoelastic Polymer Solutions. \textit{Sci. Rep.} 2022, 12, 4697.
\bibitem{r90} Marshall, K. A.; Liedtke, A. M.; Todt, A. H.; Walker, T. W. Extensional Rheometry with a Handheld Mobile Device. \textit{Exp. Fluids} 2017, 58:69, 9.
\bibitem{r91} Oliveira, M. S. N.; McKinley, G. H. Iterated Stretching and Multiple Beads-on-a-String Phenomena in Dilute Solutions of Highly Extensible Flexible Polymers. \textit{Phys. Fluids} 2005, 17, 071704:1–4.
\bibitem{r92} Oliveira, M. S. N.; Yeh, R.; McKinley, G. H. Iterated Stretching, Extensional Rheology and Formation of Beads-on-a-String Structures in Polymer Solutions. \textit{J. Non-Newtonian Fluid Mech.} 2006, 137, 137–148.
\bibitem{r93} Pack, M. Y.; Yang, A.; Perazzo, A.; Qin, B.; Stone, H. A. Role of Extensional Rheology on Droplet Bouncing. \textit{Phys. Rev. Fluids} 2019, 4, 123603.
\bibitem{r94} Rubio, M.; Ponce-Torres, A.; Vega, E. J.; Montanero, J. M. Experimental Analysis of the Extensional Flow of Very Weakly Viscoelastic Polymer Solutions. \textit{Materials} 2020, 13, 192.
\bibitem{r95} Chang, H.-C.; Demekhin, E. A.; Kalaidin, E. Iterated Stretching of Viscoelastic Jets. \textit{Phys. Fluids} 1999, 11, 1717–1737.
\bibitem{r96} Sattler, R.; Wagner, C.; Eggers, J. Blistering Pattern and Formation of Nanofibers in Capillary Thinning of Polymer Solutions. \textit{Phys. Rev. Lett.} 2008, 100.
\bibitem{r97} Subbotin, A. V.; Semenov, A. N. Phase Separation in Dilute Polymer Solutions at High-Rate Extension. \textit{J. Polym. Sci., Part B: Polym. Phys.} 2016, 54, 1066–1073.
\bibitem{r98} Subbotin, A. V.; Semenov, A. N. Dynamics of Dilute Polymer Solutions at the Final Stages of Capillary Thinning. \textit{Macromolecules} 2022, 55, 2096–2108.
\bibitem{r99} Jimenez, L. N.; Martínez Narváez, C. D. V.; Sharma, V. Capillary Breakup and Extensional Rheology Response of Food Thickener Cellulose Gum (NaCMC) in Salt-Free and Excess Salt Solutions. \textit{Phys. Fluids} 2020, 32, 012113.
\bibitem{r100} Jimenez, L. N.; Martínez Narváez, C. D. V.; Sharma, V. Solvent Properties Influence the Rheology and Pinching Dynamics of Polyelectrolyte Solutions: Thickening the Pot with Glycerol and Cellulose Gum. \textit{Macromolecules} 2022, 55, 8117–8132.
\bibitem{r101} Prabhakar, R.; Gadkari, S.; Gopesh, T.; Shaw, M. J. Influence of Stretching Induced Self-Concentration and Self-Dilution on Coil-Stretch Hysteresis and Capillary Thinning of Unentangled Polymer Solutions. \textit{J. Rheol.} 2016, 60, 345–366.
\bibitem{r102} Prabhakar, R.; Sasmal, C.; Nguyen, D. A.; Sridhar, T.; Prakash, J. R. Effect of Stretching-Induced Changes in Hydrodynamic Screening on Coil-Stretch Hysteresis of Unentangled Polymer Solutions. \textit{Phys. Rev. Fluids} 2017, 2, 011301.
\bibitem{r103} Hallmark, B.; Wilson, D. I.; Pistre, N. Characterization of Extensional Rheological Filament Stretching with a Dual-Mode Giesekus Model. \textit{AIChE J.} 2016, 62, 2188–2199.
\bibitem{r104} Wagner, C.; Bourouiba, L.; McKinley, G. H. An Analytic Solution for Capillary Thinning and Breakup of FENE-P Fluids. \textit{J. Non-Newtonian Fluid Mech.} 2015, 218, 53–61.
\bibitem{r105} Bazilevskii, A. V.; Entov, V. M.; Lerner, M. M.; Rozhkov, A. N. Failure of Polymer Solution Filaments. \textit{Polym. Sci., Ser. A} 1997, 39, 316–324.
\bibitem{r106} Boyko, E.; Stone, H. A. Perspective on the Description of Viscoelastic Flows Via Continuum Elastic Dumbbell Models. \textit{J. Eng. Math.} 2024, 147, 5.
\bibitem{r107} Shaqfeh, E. S. G.; Fredrickson, G. H. The Hydrodynamic Stress in a Suspension of Rods. \textit{Phys. Fluids A} 1990, 2, 7–24.
\bibitem{r108} Larson, R. G. \textit{The Structure and Rheology of Complex Fluids}. Oxford University Press: New York, 1999.
\bibitem{r109} Pincus, I.; Calabrese, V.; Haward, S. J.; McKinley, G. H. Numerical Analysis of Capillarity-Driven Thinning Rheometry for Polydisperse Polymer Solutions. \textit{arXiv preprint arXiv:2607.10376} 2026.
\bibitem{r110} Soetrisno, D. D.; Martínez Narváez, C. D. V.; Sharma, V.; Conrad, J. C. Concentration Regimes for Extensional Relaxation Times of Unentangled Polymer Solutions. \textit{Macromolecules} 2023, 56, 4919–4928.
\bibitem{r111} Schroeder, C. M.; Babcock, H. P.; Shaqfeh, E. S. G.; Chu, S. Observation of Polymer Conformation Hysteresis in Extensional Flow. \textit{Science} 2003, 301, 1515–1519.
\bibitem{r112} Schroeder, C. M.; Shaqfeh, E. S. G.; Chu, S. Effect of Hydrodynamic Interactions on DNA Dynamics in Extensional Flow: Simulation and Single Molecule Experiment. \textit{Macromolecules} 2004, 37, 9242–9256.
\bibitem{r113} Hsieh, C. C.; Larson, R. G. Modeling Hydrodynamic Interaction in Brownian Dynamics: Simulations of Extensional and Shear Flows of Dilute Solutions of High Molecular Weight Polystyrene. \textit{J. Rheol.} 2004, 48, 995–1021.
\bibitem{r114} Hsieh, C. C.; Larson, R. G. Prediction of Coil-Stretch Hysteresis for Dilute Polystyrene Molecules in Extensional Flow. \textit{J. Rheol.} 2005, 49, 1081–1089.
\bibitem{r115} Hsieh, C. C.; Li, L.; Larson, R. G. Modeling Hydrodynamic Interaction in Brownian Dynamics: Simulations of Extensional Flows of Dilute Solutions of DNA and Polystyrene. \textit{J. Non-Newtonian Fluid Mech.} 2003, 113, 147–191.
\bibitem{r116} Martínez Narváez, C. D. V.; Dinić, J.; Lu, X.-L.; Wang, C.; Rock, R.; Sun, H.; Sharma, V. Rheology and Pinching Dynamics of Associative Polysaccharide Solutions. \textit{Macromolecules} 2021, 54, 6372–6388.
\bibitem{r117} Calabrese, V.; Shen, A. Q.; Haward, S. J. How Do Polymers Stretch in Capillary-Driven Extensional Flows? \textit{Macromolecules} 2024, 57, 9668–9676.
\bibitem{r118} Zhang, D. Y.; Calabrese, M. A. Temperature-Controlled Dripping-onto-Substrate (DoS) Extensional Rheometry of Polymer Micelle Solutions. \textit{Soft Matter} 2022, 18, 3993–4008.
\bibitem{r119} Xu, M.; Li, X.; Riseman, A.; Frostad, J. M. Quantifying the Effect of Extensional Rheology on the Retention of Agricultural Sprays. \textit{Phys. Fluids} 2021, 33, 032107.
\bibitem{r120} Ewaldz, E.; Randrup, J.; Brettmann, B. Solvent Effects on the Elasticity of Electrospinnable Polymer Solutions. \textit{ACS Polym. Au} 2021, 2, 108–117.
\bibitem{r121} Upoma, M. A.; He, Z.; Tran, H.; Sivells, T.; Cyran, J. D.; Pack, M. Y. Effects of Dye Addition on the Rheological Properties of Aqueous Polymer Solutions. \textit{Langmuir} 2024, 40, 19377–19387.
\bibitem{r122} Raheja, K.; Shorin, A.; Gagnon, D. G.; Lutz, R.; Hasan, M. B.; Singh, M.; Parker, S. M.; Morozova, S.; Karayilan, M. Thermoresponsive and Flow Behavior of Hyperbranched Polymers from ATRP Inimer. \textit{J. Polym. Sci.} 2025, 63, 5115–5130.
\bibitem{r123} Gu, C.; Du, Z.; Ouyang, X.; Xiang, H.; Zhu, M.; Luo, J.; Liu, G. Pinching Dynamics of Telechelic Associating and Coupling Polymers. \textit{Macromolecules} 2022, 55, 7059–7070.
\bibitem{r124} Murdoch, T. J.; Pashkovski, E.; Patterson, R.; Carpick, R. W.; Lee, D. Sticky but Slick: Reducing Friction Using Associative and Nonassociative Polymer Lubricant Additives. \textit{ACS Appl. Polym. Mater.} 2020, 2, 4062–4070.
\bibitem{r125} Al Zahabi, K.; Hassan, L.; Maldonado, R.; Boehm, M. W.; Baier, S. K.; Sharma, V. Pinching Dynamics, Extensional Rheology, and Stringiness of Saliva Substitutes. \textit{Soft Matter} 2024, 20, 2547–2561.
\bibitem{r126} Jimenez, L. N.; Narváez, C. D. V. M.; Xu, C.; Bacchi, S.; Sharma, V. The Rheologically-Complex Fluid Beauty of Nail Lacquer Formulations. \textit{Soft Matter} 2021, 17, 5197–5213.
\bibitem{r127} Rosello, M.; Sur, S.; Barbet, B.; Rothstein, J. P. Dripping-onto-Substrate Capillary Breakup Extensional Rheometry of Low-Viscosity Printing Inks. \textit{J. Non-Newtonian Fluid Mech.} 2019, 266, 160–170.
\bibitem{r128} Keshavarz, B.; Houze, E. C.; Moore, J. R.; Koerner, M. R.; McKinley, G. H. Ligament Mediated Fragmentation of Viscoelastic Liquids. \textit{Phys. Rev. Lett.} 2016, 117, 154502.
\bibitem{r129} Park, J. I.; Hong, S.; Jin, D.; Lee, W. J.; Kim, K. J.; Lee, Y. K.; Lee, S. W.; Ahn, K. H.; Hwang, J.; Kim, J. M. Microfluidic Shape Analysis of Non-Spherical Graphite for Li-Ion Batteries Via Viscoelastic Particle Focusing. \textit{Small} 2024, 2404456.
\bibitem{r130} Fang, Y.; Dulaney, A. D.; Gadley, J.; Maia, J. M.; Ellison, C. J. Manipulating Characteristic Timescales and Fiber Morphology in Simultaneous Centrifugal Spinning and Photopolymerization. \textit{Polymer} 2015, 73, 42–51.
\bibitem{r131} Fang, Y.; Dulaney, A. R.; Gadley, J.; Maia, J.; Ellison, C. J. A Comparative Parameter Study: Controlling Fiber Diameter and Diameter Distribution in Centrifugal Spinning of Photocurable Monomers. \textit{Polymer} 2016, 88, 102–111.
\bibitem{r132} Kutzli, I.; Gibis, M.; Baier, S. K.; Weiss, J. Electrospinning of Whey and Soy Protein Mixed with Maltodextrin–Influence of Protein Type and Ratio on the Production and Morphology of Fibers. \textit{Food Hydrocolloids} 2019, 93, 206–214.
\bibitem{r133} Turan, D.; Gibis, M.; Gunes, G.; Baier, S. K.; Weiss, J. The Impact of the Molecular Weight of Dextran on Formation of Whey Protein Isolate (WPI)–Dextran Conjugates in Fibers Produced by Needleless Electrospinning after Annealing. \textit{Food Funct.} 2018, 9, 2193–2200.
\bibitem{r134} Rošic, R.; Pelipenko, J.; Kocbek, P.; Baumgartner, S.; Bešter-Rogač, M.; Kristl, J. The Role of Rheology of Polymer Solutions in Predicting Nanofiber Formation by Electrospinning. \textit{Eur. Polym. J.} 2012, 48, 1374–1384.
\bibitem{r135} Mengistu Lemma, S.; Bossard, F.; Rinaudo, M. Preparation of Pure and Stable Chitosan Nanofibers by Electrospinning in the Presence of Poly(ethylene oxide). \textit{Int. J. Mol. Sci.} 2016, 17, 1790.
\bibitem{r136} Mirtič, J.; Balažic, H.; Zupančič, Š.; Kristl, J. Effect of Solution Composition Variables on Electrospun Alginate Nanofibers: Response Surface Analysis. \textit{Polymers} 2019, 11, 692.
\bibitem{r137} Rieger, K. A.; Birch, N. P.; Schiffman, J. D. Electrospinning Chitosan/Poly(ethylene oxide) Solutions with Essential Oils: Correlating Solution Rheology to Nanofiber Formation. \textit{Carbohydr. Polym.} 2016, 139, 131–138.
\bibitem{r138} Pakravan, M.; Heuzey, M.-C.; Ajji, A. A Fundamental Study of Chitosan/PEO Electrospinning. \textit{Polymer} 2011, 52, 4813–4824.
\end{thebibliography}
\end{document}